\documentclass[11pt]{article}
\usepackage[margin=1in]{geometry}
\usepackage[T1]{fontenc}
\usepackage{lmodern}
\usepackage{amsmath,amssymb,amsthm,mathtools}
\usepackage{microtype,enumitem,needspace}
\usepackage{xcolor}
\usepackage[normalem]{ulem}
\usepackage[colorlinks=true,linkcolor=blue,citecolor=blue,urlcolor=blue]{hyperref}

\setlist[enumerate]{itemsep=3pt,topsep=5pt}
\setlist[itemize]{itemsep=3pt,topsep=5pt}
\newtheorem{theorem}{Theorem}[section]
\newtheorem{lemma}[theorem]{Lemma}
\newtheorem{corollary}[theorem]{Corollary}

\theoremstyle{definition}
\newtheorem{definition}[theorem]{Definition}
\newtheorem{construction}[theorem]{Construction}

\newcommand{\bits}{\{0,1\}}
\newcommand{\negl}{\mathsf{negl}}

\newcommand{\Gen}{\mathsf{Gen}}
\newcommand{\KeyGen}{\mathsf{KeyGen}}
\newcommand{\Mint}{\mathsf{Mint}}
\newcommand{\Verify}{\mathsf{Verify}}

\newcommand{\Maj}{\mathsf{Maj}}
\newcommand{\ket}[1]{\lvert #1\rangle}
\newcommand{\bra}[1]{\langle #1\rvert}
\newcommand{\A}{\mathcal A}
\newcommand{\D}{\mathcal D}
\newcommand{\Hyb}{\mathsf H}

\title{Semi-Quantum Money from Trapdoor One-Way Permutations}
\author{Mohammed Barhoush\\ \small IonQ Inc.}
\date{}
\begin{document}
\maketitle
\begin{abstract}
The learning with errors (\textsf{LWE}) assumption underlies many quantum cryptographic primitives with classical communication. Recent work has established the post-quantum security of the NOVY statistically hiding commitment scheme (CRYPTO'92) from trapdoor one-way permutations (\textsf{TDOWP}s). A coherent execution of NOVY provides a form of remote state preparation similar to that used in \textsf{LWE}-based constructions, but with more rounds of classical interaction. This suggests an alternative route to these quantum cryptographic primitives based on \textsf{TDOWP}s.

Our first result is a construction of memoryless private semi-quantum money from  \textsf{TDOWP}s. Minting and verification use only classical communication with a classical bank. The bank keeps only a fixed secret key, and honest verification consumes the note. Previous work built this primitive with \textsf{LWE}. 

Second, we construct publicly verifiable semi-quantum money from
subexponential \textsf{TDOWP}s and quantum-secure indistinguishability
obfuscation (\textsf{iO}) for classical circuits. By a known conversion,
this also gives a construction assuming subexponential security of both
one-way functions and \textsf{iO}. Minting uses
polynomially many rounds of classical communication with a classical
bank. Users can verify a note using its classical public key, and the
holder can destroy the note to produce a classically verifiable
certificate. Prior constructions use subexponential \textsf{LWE} and \textsf{iO}.

\end{abstract}
\newpage
\section{Introduction}
\subsection{Background}

Quantum cryptography uses quantum information to achieve tasks that are impossible with classical information alone. A basic example is quantum money, introduced by Wiesner~\cite{Wiesner}. A banknote is a quantum state that a user can spend but cannot efficiently copy into additional valid notes. In the original setting, the bank prepares and distributes quantum states. This requires the bank to have quantum hardware and access to quantum communication channels. It is therefore natural to ask whether the bank can remain entirely classical. This would allow the bank to use existing communication networks without preparing, storing, or transmitting quantum states.

Radian and Sattath~\cite{RS} formalized this goal through semi-quantum money. A quantum user prepares a note by exchanging classical messages with the bank and can later redeem it through classical communication. In the public-key setting, quantum users can also verify notes locally using a classical public key~\cite{Shmueli}. Previous work constructs private-key semi-quantum money from the \textsf{LWE} assumption alone~\cite{RS}, {and public-key quantum money with classical minting from \textsf{LWE} together with \textsf{iO}~\cite{Shmueli,KKRleash}.}

The same restriction to classical communication is useful beyond money. A classical party may wish to delegate a quantum computation, test a quantum device, or certify its measurements~\cite{Mahadev,BCMVV,BGKM}. Here, again \textsf{LWE} turns out to be very powerful in attaining these applications. 

The reliance on \textsf{LWE} across these constructions motivates the study of alternative assumptions. Recent proposed quantum attacks have drawn further attention to this question. Anthropic presented quasi-polynomial-time quantum algorithms for certain structured lattice problems, including some versions of \textsf{Ring-LWE} and \textsf{Module-LWE} \cite{Ant26}. While no analogous attack is currently known against standard \textsf{LWE}, this development highlights how quickly the cryptanalytic landscape can evolve. A successful attack on a widely used assumption could affect many constructions simultaneously. It is therefore important to understand which of these applications can be obtained without relying on \textsf{LWE}.

\textsf{LWE} supports these applications through two main tools: fully homomorphic encryption (\textsf{FHE}) and noisy trapdoor claw-free functions (\textsf{NTCF}s). {Informally, \textsf{FHE} allows} computation on encrypted data without revealing the underlying inputs. Its quantum counterpart allows a quantum server to evaluate quantum circuits on encrypted inputs while a classical client retains the secret decryption key. Such schemes can be constructed from \textsf{LWE} for circuits of a prescribed polynomial depth~\cite{MahadevFHE,BrakerskiFHE}. Shmueli~\cite{Shmueli} uses quantum homomorphic encryption to let a classical bank delegate the preparation of publicly verifiable quantum banknotes while hiding their secret description.

{\textsf{NTCF}s, the second tool, allow} a quantum party to prepare a superposition of two matching preimages and send the corresponding image to a classical party~\cite{BCMVV}. The classical party can use the trapdoor to recover both preimages and identify the intended state, while an efficient quantum adversary cannot find both preimages. This ability supports quantum money with classical communication~\cite{RS}, blind delegation~\cite{BK}, classical verification of quantum computation~\cite{Mahadev}, and qubit certification~\cite{BGKM}.

\textsf{TDOWP}s provide a natural candidate for such an alternative foundation. They are hard to invert without a secret trapdoor, but do not require the additional claw-free structure. Moreover, combining prior results~\cite{TZ,SZ,BCMVV} rules out fully black-box quantum constructions of \textsf{NTCF}s from \textsf{TDOWP}s. Obtaining these applications directly from \textsf{TDOWP}s would therefore provide an alternative route to previous constructions.

This leads to the following question:
\begin{samepage}
\begin{center}
\emph{Can we replace \textsf{LWE} with \textsf{TDOWP}s in semi-quantum money and other quantum cryptographic protocols with classical communication?}
\end{center}
\end{samepage}

\subsection{Our Results}
In this work, we find that \textsf{TDOWP}s can indeed replace \textsf{NTCF}s in many applications. Our main result is memoryless private semi-quantum money from \textsf{TDOWP}s. Previous work \cite{RS} achieved this from \textsf{NTCF}s.

\begin{theorem}[Semi-quantum money, informal]\label{thm:informal}
Assuming \textsf{TDOWP}s, there exists private semi-quantum money with a classical bank and classical communication. 
\end{theorem}

 We use the semi-quantum money setting of Radian and Sattath~\cite{RS}. The bank keeps only a fixed secret key between sessions. In other words, the bank is memoryless: it keeps neither a list of issued notes nor a record of previous payments. The scheme is secure against polynomially many malicious minting sessions and adaptive verification attempts, with all sessions run sequentially. Verification is private because it requires the bank's secret key.

The starting point is the recent post-quantum security results for the NOVY commitment scheme~\cite{NOVY}, established concurrently by Dupuis, Ligez, Medhioub, Salvail, and Thibodeau~\cite{DLMST} and by Chen, Wang, and Xie~\cite{CWX}. Combined with the coherent construction of Morimae and Yamakawa~\cite{MY}, it gives search-secure remote state preparation (\textsf{RSP}) against quantum receivers. An honest receiver prepares a superposition of two distinct strings known to the classical sender. Search security means that an efficient malicious receiver cannot recover both strings. The trapdoor is needed for the sender to recover both strings.

The transformation of Bartusek and Khurana~\cite{BK} then gives \textsf{OSP}. The classical sender chooses a basis and learns the label of a qubit prepared in that basis, while the basis remains hidden from an efficient malicious receiver. We use these classical state-preparation protocols to allow users to receive a quantum banknote through classical communication, obtaining our semi-quantum money scheme.

Our second contribution is publicly verifiable semi-quantum money from subexponential \textsf{TDOWP}s and \textsf{iO}. Shmueli~\cite{Shmueli} previously obtained this primitive from subexponential \textsf{LWE} and the same obfuscation assumption. {Kalai, Khurana, and Raizes~\cite{KKRleash} also obtain public-key quantum money with classical minting from \textsf{LWE} and \textsf{iO}, without requiring subexponential hardness.}

\begin{theorem}[Public semi-quantum money, informal]\label{thm:informal-public}
Assuming subexponential \textsf{TDOWP}s and \textsf{iO}, there exists publicly verifiable semi-quantum money with a classical bank, polynomial-round classical minting, and classical certificates of destruction.
\end{theorem}

Our minting protocol uses polynomially many rounds of classical communication with a classical bank. Any quantum party can verify a note locally using its classical public key, and the holder can destroy the note to produce a classically verifiable certificate. 

Shmueli and Zhandry~\cite{SZ} construct \textsf{TDOWP}s from
subexponentially secure \textsf{OWF}s and \textsf{iO}. Combining their construction with our result gives the following
corollary. Both assumptions are understood against quantum adversaries
with quantum advice.

\begin{corollary}[Public semi-quantum money from \textsf{OWF}s and \textsf{iO}, informal]
\label{cor:informal-public-io}
Assuming subexponential security of \textsf{OWF}s and \textsf{iO},
there exists publicly verifiable semi-quantum money with a classical
bank, polynomial-round classical minting, and classical certificates
of destruction.
\end{corollary}

Shmueli's construction of public semi-quantum money~\cite{Shmueli} uses quantum fully homomorphic encryption, which can be based on subexponential \textsf{LWE}, together with \textsf{iO}. Our corollary replaces subexponential \textsf{LWE} with a potentially weaker
assumption, the existence of subexponentially secure \textsf{OWF}s,
at the cost of requiring subexponentially secure \textsf{iO}~\cite{SZ}.
Shmueli's construction could also be instantiated under other
assumptions if they yield quantum fully homomorphic encryption
with the required security.

\textsf{OSP} also gives further applications through existing compilers~\cite{BK,BGKM,BLM}. For these results, we assume that the \textsf{TDOWP}s are secure with quantum advice, as required by the imported security statements.

\begin{corollary}[Further applications, informal]\label{cor:informal-applications}
Assume \textsf{TDOWP}s secure with quantum advice exist. Then there exist protocols with classical communication for:
\begin{enumerate}
\item Blind delegation of quantum computation.
\item Certification of qubit measurements.
\item Classical verification arguments for \textsf{QMA}, with polynomially many rounds.
\end{enumerate}
\end{corollary}

Notably, prior work rules out fully black-box quantum constructions of \textsf{NTCF}s from \textsf{TDOWP}s~\cite{TZ,BCMVV}. This further motivates our approach of obtaining these applications directly from \textsf{TDOWP}s. Specifically, Morimae and Yamakawa~\cite{MY} construct polynomial-round proofs of quantumness from classically secure \textsf{TDOWP}s. Meanwhile, Tomer and Zhandry~\cite{TZ} show that constant-round proofs of quantumness cannot be constructed from \textsf{iO} and one-way functions (\textsf{OWF}s) in a fully black-box quantum manner. {Shmueli and Zhandry~\cite{SZ} show how to build \textsf{TDOWP}s from subexponentially secure \textsf{iO} and \textsf{OWF}s.} Since \textsf{NTCF}s yield a four-message proof of quantumness~\cite{BCMVV}, this lower bound also rules out fully black-box quantum constructions of \textsf{NTCF}s from \textsf{TDOWP}s. 

We also believe that the oracle framework of~\cite{CKMSTY} gives a direct proof of this separation between \textsf{NTCF}s and \textsf{TDOWP}s. Their non-collapsing measurement oracle takes a circuit description and returns repeated samples from its quantum states without disturbing them. For an \textsf{NTCF} construction using only the base oracle, two samples after measuring the image register reveal a claw with constant probability. Meanwhile, \textsf{TDOWP}s {can be built from the base oracle} and remain secure against this measurement oracle~\cite{CKMSTY}, \footnote{{The base oracle supports subexponentially secure \textsf{OWP}s and \textsf{iO} against the measurement oracle~\cite[Corollary~8.4]{CKMSTY}. These imply \textsf{TDOWP}s by~\cite{SZ}.}} {suggesting an alternative proof of the black-box separation between \textsf{NTCF}s and \textsf{TDOWP}s.}

\subsection{Discussion}

Our results show that several fundamental quantum cryptographic primitives can be built from \textsf{TDOWP}s without assuming a \textsf{NTCF} family. This highlights the utility of the NOVY scheme~\cite{NOVY} in quantum cryptography, beyond its classical applications to commitments and zero-knowledge arguments.

A limitation of our approach is that NOVY requires a number of communication rounds linear in the permutation input length. Obtaining these applications with fewer rounds, {from \textsf{TDOWP}s}, remains an interesting open problem. {Obtaining constant-round \textsf{OSP} from \textsf{TDOWP}s by a fully black-box quantum construction faces the barriers discussed above~\cite{TZ,BK}.} 

Another important direction is to extend our approach to weaker assumptions, such as general trapdoor one-way functions. Classically, generalizations of NOVY yield statistically hiding commitments from arbitrary \textsf{OWF}s~\cite{HNORV}. However, these results do not directly provide the quantum security and state-preparation guarantees needed here. Adapting their inversion and randomness-extraction arguments to the quantum setting, while preserving the required state-preparation structure, remains an important open direction.

A complementary direction is to construct \textsf{TDOWP}s from a broader range of assumptions. {Shmueli and Zhandry~\cite{SZ} construct \textsf{TDOWP}s from subexponentially secure \textsf{iO} and \textsf{OWF}s, but \textsf{iO} is a strong assumption.} Obtaining \textsf{TDOWP}s from weaker assumptions would be an important contribution and would provide additional foundations for the applications developed in this work.

\subsection{Related Work}\label{sec:related}
\paragraph{Interactive hashing and state preparation.}
Naor, Ostrovsky, Venkatesan, and Yung~\cite{NOVY} used interactive hashing to construct statistically hiding commitments and zero-knowledge arguments from one-way permutations (\textsf{OWP}s). {Yan~\cite{Yan} proved quantum binding for NOVY with \emph{quantum} communication when the committer is honest during the commitment phase.} The post-quantum, classical communication setting had remained a difficult open problem until recently. Three works concurrently establish post-quantum security for NOVY and its generalizations. The earliest of these works, by Chen, Wang, and Xie~\cite{CWX}, proves quantum sum-binding for NOVY. It also extends the construction to commitments with classical communication from efficiently verifiable one-way puzzles with nearly uniform puzzle distributions. Dupuis, Ligez, Medhioub, Salvail, and Thibodeau~\cite{DLMST} prove sum-binding and collapse-binding for NOVY and obtain post-quantum perfect zero-knowledge arguments for \textsf{NP} from \textsf{OWP}s. Chevalier, Holin, and Vu~\cite{CHV} prove post-quantum two-opening binding for multi-output interactive hashing with arbitrary relations. Their applications include perfectly hiding commitments from \textsf{OWP}s and classical verification of \textsf{BQP} from \textsf{TDOWP}s.

Morimae and Yamakawa~\cite{MY} already proposed running the NOVY protocol interaction coherently to prepare a two-term superposition from \textsf{TDOWP}s. They proved search security against classical receivers and obtained proofs of quantumness from classically secure \textsf{TDOWP}s. They left security against quantum receivers open. We use the same coherent construction and obtain its quantum search security from~\cite{DLMST}. 

\paragraph{Oblivious and verifiable state preparation.}
{Cojocaru, Colisson, Kashefi, and Wallden~\cite{QFactory} gave an earlier protocol for classical preparation of BB84 states with basis hiding against malicious receivers, based on \textsf{LWE}.}

Bartusek and Khurana~\cite{BK} define \textsf{OSP} and show how to obtain it from a search-secure claw-state generator. Informally, the classical sender chooses the standard or Hadamard basis and learns which basis state an honest quantum receiver prepares. The chosen basis remains hidden from an efficient malicious receiver. Our \textsf{OSP} construction is an explicit instantiation of that transformation. {Branco, Malavolta, and Maradni~\cite{BMM} also construct two-message \textsf{OSP} from a lattice-isomorphism assumption, with arbitrarily small inverse-polynomial correctness error.} 

Stronger state-preparation guarantees have also been studied. Gheorghiu and Vidick~\cite{GV} give computationally secure, composable remote preparation with verification and apply it to blind and verifiable delegated computation. Gheorghiu, Metger, and Poremba~\cite{GMP} give parallel remote preparation of BB84 states and use it to replace quantum communication in several cryptographic protocols. These works provide certification or composable simulation guarantees against malicious receivers. Our \textsf{RSP} theorem establishes honest correctness and hardness of recovering both strings. It does not itself establish either of those stronger state-certification guarantees.

{Zhang~\cite{ZhangRSP} obtains verifiable remote state preparation without the adaptive hardcore-bit condition and derives classical verification from group-action assumptions. Kalai, Khurana, and Raizes~\cite{KKRleash} obtain remote preparation of arbitrary efficiently preparable states and maliciously secure delegation from \textsf{LWE}.} 

\paragraph{Quantum money with a classical bank.}
Wiesner~\cite{Wiesner} introduced quantum money using states prepared in secret bases. Gavinsky~\cite{Gavinsky} gave quantum money with classical verification, but where minting still required preparing and distributing quantum states. Radian and Sattath~\cite{RS} introduced classical minting and the resulting notion of semi-quantum money. In particular, they constructed private memoryless semi-quantum money from \textsf{NTCF}s. We use their setting and draw on their approach of guessing successful verification positions and protecting verification data with classical cryptography. Our bank uses pseudorandom functions (\textsf{PRF}s)~\cite{Zhandry} for the latter purpose. Shmueli~\cite{Shmueli} constructs public-key semi-quantum money from \textsf{iO} and subexponential \textsf{LWE}. 

Bartusek and Khurana~\cite{BK} give the same-basis block test used here. Their money implication starts with two-message \textsf{OSP} and uses the puzzle amplification theorem of Radian and Sattath~\cite{RS}. They leave the extension to interactive \textsf{OSP} for future work in their footnote~8. Our direct security proof handles polynomial-round \textsf{OSP}, resolving this extension for the money application.

\paragraph{Tests of quantumness and qubit certification.}
Brakerski, Christiano, Mahadev, Vazirani, and Vidick~\cite{BCMVV} gave a cryptographic test of quantumness and certified randomness using \textsf{NTCF}s with an adaptive hardcore-bit property. Kahanamoku-Meyer, Choi, Vazirani, and Yao~\cite{KMCVY} gave a computational Bell test that avoids the adaptive hardcore-bit requirement. {Metger and Vidick~\cite{MV} gave a classical protocol that certifies a Bell pair and its measurements under computational assumptions.} Brakerski, Gheorghiu, Kahanamoku-Meyer, Porat, and Vidick~\cite{BGKM} showed that protocols fitting a common template also certify qubit measurements: near-optimal quantum success forces the response observables to nearly anticommute. Our qubit corollary applies their theorem to the \textsf{OSP} test of~\cite{BK}. It gives a measurement guarantee beyond the classical soundness of a proof of quantumness. {Bartusek and Shalit~\cite{BS} give complementary lower bounds by deriving key agreement from suitable tests that certify non-commuting measurements.} 

Spekkens et al.~\cite{SBKTP} study parity-oblivious multiplexing.
In the two-bit case, a sender encodes two bits, and a receiver
is asked to guess one of them. The encoding must hide their parity.
They show that a qubit allows success probability $\cos^2(\pi/8)$,
whereas any classical encoding succeeds with probability at most $3/4$.

Our qubit test gives a computational analogue of this task from
\textsf{TDOWP}s, using only classical communication. The two bits
are $s$ and $s\oplus\beta$, and the verifier's challenge selects
which bit the prover must guess. Their parity is exactly $\beta$,
which remains computationally hidden by \textsf{OSP} basis hiding.
Corollary~\ref{cor:qubit} establishes the same classical and quantum
bounds, up to negligible terms, and also certifies the prover's
measurements. In a related direction, Arora, Bharti, Cojocaru, and
Coladangelo~\cite{ABCC} compile contextuality games into tests
with a single quantum device.

\paragraph{Blind delegation and classical verification.}
Mahadev~\cite{Mahadev} established classical verification of quantum computation through a cryptographic measurement protocol. Kalai, Lombardi, Vaikuntanathan, and Yang~\cite{KLVY} introduced a method using quantum homomorphic encryption to compile nonlocal games into single-prover interactions. Metger, Natarajan, and Zhang~\cite{MNZ} developed this approach into succinct classical arguments for \textsf{QMA} using a restricted form of quantum homomorphic encryption and collapsing hash functions. These works provide much of the verification framework used by later \textsf{OSP} compilers. {Bacho, Kulpe, Malavolta, Schmidt, and Walter~\cite{BKMSW} independently construct blind delegation and compiled nonlocal games from plain trapdoor claw-free functions, obtaining classical verification of \textsf{BQP}.}

Bartusek and Khurana~\cite{BK} obtain blind delegation and \textsf{BQP} verification from \textsf{OSP}. Bartusek, Liu, and Malavolta~\cite{BLM} obtain a polynomial-round classical-verifier \textsf{QMA} argument from \textsf{OSP} alone, and add collapsing hash functions for succinctness. Our \textsf{QMA} corollary instantiates their first implication, retaining its quantum-advice security convention. Our blind-delegation, qubit-certification, and verification results are consequences of these existing compilers. They use polynomial-round \textsf{OSP} and do not require a new compiler.

{Kalai, Khurana, and Raizes~\cite{KKRcat} obtain single-copy, witness-preserving classical verification of \textsf{QMA} from \textsf{LWE}, with negligible errors when the original verifier accepts the supplied witness with overwhelming probability. Our repetition argument instead uses fresh witness copies. Bartusek and Malavolta~\cite{BM} obtain succinct \textsf{QMA} arguments from collapsing hash functions, but their protocol uses a quantum verifier and quantum communication.}

\paragraph{Quantum black-box and oracle separations.}
Classical black-box separations require additional arguments when the construction and reduction can make quantum queries. Hosoyamada and Yamakawa~\cite{HY} formalize quantum fully black-box reductions and separate collision-resistant hashing from \textsf{OWP}s, including \textsf{TDOWP}s. \c{C}akan, Khurana, Morimae, Shirakawa, Tomer, and Yamakawa~\cite{CKMSTY} develop an oracle-comparison technique and show that \textsf{OWP}s can remain secure even against a non-collapsing measurement oracle. This oracle allows repeated samples from a quantum state without changing it. There is a rich literature on black-box barriers and oracle separations across quantum cryptography~\cite{BNY25,BarPRS25,BMNY26,BMM26,BB26}. Such results support the idea that some assumptions cannot be built from other assumptions in a black-box manner.

\section{Technical Overview}\label{sec:overview}
We focus on the quantum-money proof. The state-preparation results and the further applications use the constructions and compilers discussed above.

\paragraph{Why the money result needs a separate proof.}
Bartusek and Khurana~\cite{BK} construct quantum money from \textsf{OSP} using the puzzle amplification theorem of Radian and Sattath~\cite{RS}. The issue is the round complexity: the hypotheses of that theorem do not cover our interactive preparation protocol. Thus, obtaining \textsf{OSP} does not immediately give the money result. We instead prove security directly from hiding the bank's basis choices. This avoids applying a separate amplification theorem to the preparation protocol.

\paragraph{The verification test.}
We use the block test of Bartusek and Khurana~\cite{BK}. A note consists of blocks of qubits. Within each block, the bank uses \textsf{OSP} to classically send qubits in the same secret basis and learns their classical labels. During verification, the bank sends an independent challenge for each block. The holder measures the qubits and returns classical answers, which the bank checks against its secret data. An honest holder uses a measurement between the standard and Hadamard bases and passes with overwhelming probability.

The test has a useful property. If answers to different challenges are both accepted for a block, comparing those answers reveals its secret basis. In particular, taking a majority of their coordinatewise differences recovers the basis. A successful double spend would therefore reveal the bases in the blocks where the challenges differ. The proof turns this observation into a contradiction with basis hiding.

\paragraph{Handling adaptive verification.}
For each note, the bank samples a string $\boldsymbol\beta\in\bits^k$, with one independent uniform bit for each of the $k$ blocks. The bit $\beta_i$ specifies the basis of block $i$: zero means the standard basis, and one means the Hadamard basis. The bank runs $L$ instances of \textsf{OSP} for input $\beta_i$. In instance $j$, the bank obtains a private bit $s_{ij}$, and an honest holder obtains the qubit
\[
Q_{ij}=H^{\beta_i}\ket{s_{ij}},
\]
where $H$ is the Hadamard gate. Thus $s_{ij}$ selects one of the two states in the basis specified by $\beta_i$. The strings $\boldsymbol\beta$ and $\boldsymbol s=(s_{ij})_{i,j}$ are the bank's verification data for this note.

The bank must recover these data during verification without keeping a record of each note. It therefore gives the holder a public classical string $h$, called the note's \emph{header}, to return during verification. The header contains an encrypted and authenticated copy of $m=\boldsymbol\beta\|\boldsymbol s$. The holder keeps this header together with the qubits. The bank keeps only its fixed secret key and discards the note's verification data. 

To verify a banknote, the holder sends the header to the bank. The bank uses its secret key to authenticate and decrypt to recover $m$. Next, the bank sends a fresh uniform challenge $\boldsymbol a\in\bits^k$. The holder measures each qubit $Q_{ij}$ using the observable $(Z+(-1)^{a_i}X)/\sqrt2$ and records $z_{ij}=0$ for outcome $+1$ and $z_{ij}=1$ for outcome $-1$. The holder returns bits $\boldsymbol z=(z_{ij})_{i,j}$. The bank accepts exactly when
\[
z_{ij}=s_{ij}\oplus a_i\beta_i
\qquad\text{for every }i\in[k]\text{ and }j\in[L].
\]
It is easy to check that an authentic banknote will be accepted. The bank then sends only the final accept or reject decision. However, a malicious counterfeiter can use this feedback to choose its next action. In the full security experiment, the counterfeiter may request polynomially many banknotes of this form and wins if he tricks the bank into accepting a larger number of banknotes than those requested.

{Our goal is to reduce this security experiment to the \textsf{OSP} security experiment.} To see the difficulty for the reduction, consider the \textsf{OSP} basis-hiding experiment. An honest classical party, called the challenger, chooses a secret basis bit $\beta$ and runs the preparation protocol with the reduction, which acts as the quantum receiver. They exchange classical messages. At the end, the challenger obtains a private bit $s$, while an honest receiver would hold the qubit $H^\beta\ket{s}$. The reduction must guess $\beta$ from this interaction, without being given $s$ or any subsequent verification feedback.

In the quantum-money experiment, however, the counterfeiter also receives the bank's decisions on its verification attempts. These decisions depend on the basis bits $\boldsymbol\beta$. When the reduction embeds an \textsf{OSP} challenge, it knows neither $\beta$ nor $s$. It must nevertheless simulate the bank's verification decisions. It also cannot directly convert the challenge state into a banknote since it does not have the header, which encrypts these bits together with the other verification data.

We first note that the challenge's header can be simulated without knowing this secret data. By the confidentiality and integrity of the authenticated encryption, we can replace each issued header by an encryption of a fixed dummy message of the same length and reject every unissued header. These changes affect the counterfeiting probability only negligibly. The authentication scheme also ensures that any banknote produced by the counterfeiter must have the same header as a banknote minted by the bank to have a non-negligible probability of being accepted. In other words, {the only way a counterfeiter can break security} with non-negligible probability is to produce two accepted banknotes with the same header.  

We now describe the simulation used by the reduction. The reduction receives the challenge state $H^\beta\ket{s}$ in the \textsf{OSP} experiment. The reduction will act as the bank and interact with the counterfeiter to use it to guess $\beta$. The counterfeiter encodes the \textsf{OSP} state in a banknote which we call the challenge banknote and issues a dummy header as described above. 

Let $M$ and $V$ bound the numbers of minting and verification queries by the counterfeiter. The reduction samples a target minting position $J$ and guesses two verification positions $P_0<Q_0$ at random. The reduction runs the algorithm of the bank honestly at all minting queries except at minting query $J$, where it instead sends the challenge banknote. For verification queries, all queries with different headers than the challenge are answered honestly while those with the challenge header are rejected except at position $P_0$ where it is accepted and at position $Q_0$ where the algorithm terminates before answering the query.  These verification decisions require no knowledge of the challenge note's private output bits.

If the counterfeiter truly does break security, then there must be some banknote such that it produces two accepted forgeries with the same header as the banknote at two positions. If this counterfeiter duplicates the $M$-th minted banknote and produces the two copies at positions $P_0,Q_0$, then the experiment behaves identically to the standard experiment and the simulation is successful. In other words, when the guesses of the positions are correct, the simulated feedback agrees with the security experiment up to the second selected answer. The counterfeiter therefore behaves identically up to that point, and both selected answers are valid. Guessing these positions loses a factor of at most $M\binom V2$. If the two challenges by the bank differ in block $i$, then,
\[
z_{ij}\oplus z'_{ij}=\beta_i
\qquad\text{for every }j\in[L].
\]
Thus the simulation recovers $\beta_i$ from any coordinate, say
$\widehat\beta_i=z_{i1}\oplus z'_{i1}$. It can use these bits {to break the security of the \textsf{OSP} protocol.} 



Finally, Theorem~\ref{thm:osp} reduces \textsf{OSP} basis hiding to \textsf{RSP} search security using the transformation of~\cite{BK}. Theorem~\ref{thm:rsp} reduces \textsf{RSP} search security to the NOVY property in Lemma~\ref{lem:novy}, which follows from \textsf{TDOWP}s through the reduction of~\cite{DLMST}.

\subsection{Publicly Verifiable Semi-Quantum Money}

{Our public-key construction is similar to Shmueli's construction~\cite{Shmueli}.} We keep his quantum banknotes and public verification procedure, but replace quantum homomorphic encryption with the \textsf{OSP}-based blind delegation of Bartusek and Khurana~\cite{BK}. This allows a classical bank to mint publicly verifiable notes from \textsf{TDOWP}s and \textsf{iO}, using polynomially many rounds of classical communication. 

\paragraph{Minting and public verification.}
The bank samples a random $\lambda$-dimensional subspace $S\subseteq\mathbb F_2^{2\lambda}$. It then uses blind delegation to ask the holder to prepare a uniform superposition over $S$, while keeping a basis of $S$ private. The honest holder obtains an encrypted version of this state,
\[
\ket{S_{\boldsymbol x,\boldsymbol z}}
=
\frac{1}{\sqrt{|S|}}
\sum_{\boldsymbol u\in S}
(-1)^{\boldsymbol z\cdot\boldsymbol u}
\ket{\boldsymbol u+\boldsymbol x}.
\]
The bank learns the strings $\boldsymbol x$ and $\boldsymbol z$, which specify the bit shifts and phase signs in the state. All communication during this preparation is classical. We obtain this blind delegation by instantiating the compiler of Bartusek and Khurana~\cite{BK} with our polynomial-round \textsf{OSP}, as in Corollary~\ref{cor:blind}. The compiler allows interactive \textsf{OSP}, so this instantiation supports the polynomially many rounds used here.

To enable public verification, the bank publishes obfuscated membership circuits for $S+\boldsymbol x$ and $S^\perp+\boldsymbol z$. Here $S^\perp$ consists of the vectors orthogonal to every vector in $S$. The bank authenticates this public verification key with a digital signature.

A verifier first checks membership in $S+\boldsymbol x$ coherently, without measuring the vector stored in the note. It then applies Hadamard gates to all qubits and checks membership in $S^\perp+\boldsymbol z$. If both checks pass, it applies the Hadamard gates again and accepts. Together, these checks project onto the intended banknote state. Successful verification therefore leaves a valid note available for later use. The holder can also destroy the note by measuring it in the computational basis. The resulting vector belongs to $S+\boldsymbol x$ and serves as a classically verifiable certificate of destruction.

\paragraph{Reducing counterfeiting to blind delegation.}
We first consider a single issuance, allowing the holder to behave maliciously throughout minting. We must rule out producing either two valid quantum notes or a valid quantum note together with a valid destruction certificate.

The goal is to reduce the money scheme to the blind delegation scheme. The main difficulty is that the reduction must give the counterfeiter a public verification key, while the blind-delegation experiment does not provide one. Hence, to reduce the security of the money scheme to the delegation scheme, we need to simulate this public key. 

In particular, in the blind delegation experiment, the reduction will send two inputs to the challenger: $S$ and another dummy input. The reduction chooses one of the inputs at random. We will analyze the case where $S$ is chosen. In that case, the challenger interacts with the reduction and allows it to prepare the state
\[
\ket{S_{\boldsymbol x,\boldsymbol z}}
= X^{\boldsymbol x}Z^{\boldsymbol z}\ket{S}.
\]
 This is the same structure as a banknote, but without the public verification key. The reduction now interacts with a counterfeiter and must supply a simulated public key without knowing the private strings $\boldsymbol x,\boldsymbol z$. Guessing these strings directly would incur an exponential loss in success probability. Instead, we move to a hybrid using larger subspaces $T_0,T_1$, as we will describe. In this hybrid, generating the public verification key requires much less information about $\boldsymbol x,\boldsymbol z$. Guessing this information incurs only a subexponential loss, which is why we assume subexponential \textsf{TDOWP}s.

We use a similar idea to Shmueli's subspace-hiding argument~\cite{Shmueli} to replace the public circuits by membership tests for larger affine spaces $T_0+\boldsymbol x$ and $T_1+\boldsymbol z$, where $T_0\supseteq S$ and $T_1\supseteq S^\perp$. This changes the counterfeiting probability only negligibly, as the security of \textsf{iO}, which is used in the public key, implies that it is difficult to distinguish this modified membership test. A larger subspace has fewer distinct translates or shifts, so identifying its translate requires fewer bits to be guessed. Concretely, choose $T_0,T_1$ so that
$T_0=\ker B_0$ and $T_1=\ker B_1$, where each matrix has only $r$ rows. Then
\[
\boldsymbol u\in T_0+\boldsymbol x
\iff B_0\boldsymbol u=B_0\boldsymbol x,
\qquad
\boldsymbol u\in T_1+\boldsymbol z
\iff B_1\boldsymbol u=B_1\boldsymbol z.
\]
The reduction knows $B_0,B_1$. It does not know the two right-hand sides, but each contains only $r$ bits. It guesses these strings and builds the circuits using its guesses. When both guesses are correct, the circuits implement exactly the enlarged membership tests, without requiring the full strings $\boldsymbol x,\boldsymbol z$.

To see how counterfeiting reveals information about $S$, consider measuring two copies of the note in the computational basis. The outcomes have the form $\boldsymbol u+\boldsymbol x$ and $\boldsymbol v+\boldsymbol x$, with $\boldsymbol u,\boldsymbol v\in S$. Adding them cancels the unknown shift:
\[
(\boldsymbol u+\boldsymbol x)+(\boldsymbol v+\boldsymbol x)
=\boldsymbol u+\boldsymbol v\in S.
\]
The same cancellation works with one note and a valid certificate. The reduction applies these measurements directly to the counterfeiter's outputs, without first verifying them. Hence, the reduction can deduce whether the challenger delegated $S$ or the dummy input.  This gives an attack on blindness. The guessing step incurs a subexponential loss, which is why we require subexponential \textsf{TDOWP}s: they supply a sufficiently strong quantitative hiding guarantee.

We extend this argument to polynomially many banknotes using the same guessing idea as in the private scheme.

\section{Preliminaries}
We recall the definitions and tools used in our constructions.
\subsection{Notation and the model}
The security parameter is $\lambda$. We write $[m]=\{1,\ldots,m\}$, and $x\leftarrow S$ for a uniform sample from a finite set. A function $\mu$ is negligible if, for every positive polynomial $p$, we have $\mu(\lambda)<1/p(\lambda)$ for all sufficiently large $\lambda$. We write $\negl(\lambda)$ for such a function. Unless stated otherwise, all string lengths and running times are polynomially bounded in $\lambda$.

\textsf{PPT} and \textsf{QPT} denote classical probabilistic and quantum polynomial time, respectively. Unless stated otherwise, cryptographic security is against quantum adversaries. We use uniform algorithms; security also allows polynomial-time generated quantum auxiliary states. A reduction may keep the adversary's auxiliary registers and residual state throughout the experiment. Our proofs do not assume that these registers are unentangled. All messages between parties are classical and are measured when received. Sessions are sequential: a minting or verification session finishes before the next starts. Within this restriction, the adversary chooses the next session using its complete classical and quantum state.

For $x,r\in\bits^n$, let $r\cdot x=\bigoplus_{j=1}^n r_jx_j$. String XOR is coordinatewise. Let $H$ be the Hadamard gate and $X,Z$ the Pauli matrices. We label the outcome of a two-outcome observable by $z\in\bits$ when its eigenvalue is $(-1)^z$. We allow ideal fixed one-qubit rotations in the presentation. Approximating all such gates to negligible total error gives the same conclusions in a finite universal gate set.

Two ensembles of quantum states and classical strings are computationally indistinguishable if every \textsf{QPT} algorithm has negligible difference in acceptance probability. 

\subsection{Trapdoor one-way permutations}
We use the \textsf{TDOWP} definition of Morimae and Yamakawa~\cite{MY}.
\begin{definition}[Trapdoor One-Way Permutations]\label{def:tdp}
A \textsf{TDOWP} is a post-quantum secure full-domain trapdoor one-way permutation. The family consists of a \textsf{PPT} key generator $\Gen$ and a length $n=n(\lambda)$, with $\lambda\le n(\lambda)\le\operatorname{poly}(\lambda)$, such that:
\begin{enumerate}
\item $(\textsf{pk},\textsf{td})\leftarrow\Gen(1^\lambda)$ specifies a permutation $f_{\textsf{pk}}:\bits^n\to\bits^n$. Both $f_{\textsf{pk}}$ and its inverse $f^{-1}_{\textsf{td}}$ are computable in deterministic polynomial time given their respective keys;
\item $f^{-1}_{\textsf{td}}(f_{\textsf{pk}}(x))=x$ for every generated key and every $x\in\bits^n$;
\item for every \textsf{QPT} $\A$,
\[
\Pr\bigl[f_{\textsf{pk}}(\A(\textsf{pk},f_{\textsf{pk}}(x)))=f_{\textsf{pk}}(x):
(\textsf{pk},\textsf{td})\leftarrow\Gen(1^\lambda),\ x\gets\bits^n\bigr]
\le\negl(\lambda).
\]
\end{enumerate}
The adversary is not given $\textsf{td}$. The term full-domain means that the permutation acts on all of $\bits^n$.
\end{definition}

\begin{definition}[Quantum-advice security]\label{def:advice}
A \textsf{TDOWP} is secure with quantum advice if the one-wayness condition in Definition~\ref{def:tdp} holds for every polynomial-size quantum circuit family $\{\A_\lambda\}_\lambda$ and every family of polynomial-qubit states $\{\sigma_\lambda\}_\lambda$, with the adversary given one copy of $\sigma_\lambda$. More precisely,
\[
\Pr\bigl[f_{\textsf{pk}}(\A_\lambda(\textsf{pk},f_{\textsf{pk}}(x),\sigma_\lambda))=f_{\textsf{pk}}(x)\bigr]
\le\negl(\lambda),
\]
where $(\textsf{pk},\textsf{td})\leftarrow\Gen(1^\lambda)$ and $x\gets\bits^{n(\lambda)}$. {The advice state $\sigma_\lambda$ is independent of the fresh key and inversion challenge.}
\end{definition}
Definition~\ref{def:advice} is a stronger security convention than Definition~\ref{def:tdp}. We use it for the further applications in Section~\ref{sec:applications} and public semi-quantum money in Section~\ref{sec:publicmoney}, so that the imported theorems apply in their stated security models.

We use the following definition of subexponential \textsf{TDOWP}s.

\begin{definition}[Subexponential \textsf{TDOWP}s]\label{def:public-subexp}
A \textsf{TDOWP} family is subexponential if there is a constant
$a\in(0,1)$ such that every family of quantum circuits of size at most
$2^{\lambda^a}$, with polynomial-qubit advice independent of the fresh key
and inversion challenge, has inversion probability at most
$2^{-\lambda^a}$ for all sufficiently large $\lambda$.
\end{definition}

The inversion experiment is the one in Definition~\ref{def:advice}.

\begin{definition}[Post-quantum \textsf{PRF}]\label{def:prf}
A keyed family $F_{\textsf{K}}:\bits^{d(\lambda)}\to\bits^{r(\lambda)}$, for some polynomials $r,d$, is a post-quantum pseudorandom function if, for every \textsf{QPT} oracle algorithm making polynomially many \emph{classical} queries,
\[
\left|\Pr[\D^{F_{\textsf{K}}}(1^\lambda)=1]-\Pr[\D^{R}(1^\lambda)=1]\right|
\le\negl(\lambda),
\]
where $\textsf{K}$ is generated honestly and $R$ is a uniformly random function on the same domain and range.
\end{definition}
Such \textsf{PRF}s follow from \textsf{OWF}s (see~\cite{Zhandry}). We need only classical-query security. Definition~\ref{def:tdp} implies the needed \textsf{OWF}s, so \textsf{PRF}s are not an additional assumption in our main theorem. 

\subsection{Remote state preparation}
We recall the claw-state generator and \textsf{OSP} notions of Bartusek and Khurana~\cite{BK}.
\begin{definition}[Remote state preparation]\label{def:rsp}
A two-term \textsf{RSP} protocol is a classical-message interaction between a \textsf{PPT} sender $S$ and a \textsf{QPT} receiver $R$. The sender outputs distinct strings $(x_0,x_1)$, in a specified order, and the receiver outputs a quantum register. It has perfect correctness if, for honest parties, the register is
\[
\ket{\psi_{x_0,x_1}}=\frac{\ket{x_0}+\ket{x_1}}{\sqrt2}.
\]
Against a malicious receiver, the sender may instead output $\bot$ on a public abort. Search security requires every \textsf{QPT} malicious receiver to have negligible probability of outputting both sender strings in a non-aborting execution. We count either output order as success.
\end{definition}
This is the search-security notion of a claw-state generator~\cite{BK}, specialized to relative phase zero. It does not force a malicious receiver to hold the prescribed state. In particular, it is not a definition of verifiable preparation of arbitrary states.

\begin{definition}[Oblivious state preparation]\label{def:osp}
An \textsf{OSP} protocol is a classical-message interaction between a \textsf{PPT} sender with input $\beta\in\bits$ and a \textsf{QPT} receiver. The sender outputs $s\in\bits$ and an honest receiver outputs $H^\beta\ket{s}$. Perfect correctness means this equality holds for every honest execution. Basis hiding means that, for every \textsf{QPT} malicious receiver $\A$,
\[
\left|\Pr[\A\text{ outputs }1\mid\beta=0]
-\Pr[\A\text{ outputs }1\mid\beta=1]\right|
\le\negl(\lambda).
\]
\end{definition}

\subsection{Private semi-quantum money}
We adapt the private memoryless semi-quantum money definition of Radian and Sattath~\cite{RS} to the sequential sessions considered here.
\begin{definition}[Memoryless private semi-quantum money]\label{def:money}
A scheme consists of the following algorithms and protocols:
\begin{itemize}
\item $\KeyGen(1^\lambda)$ produces a classical secret bank key $\textsf{K}$.
\item $\Mint(\textsf{K})$ is a classical-message interaction between the classical bank and a quantum user. An honest user receives a classical header $h$ and retains a quantum state $\rho$.
\item $\Verify(\textsf{K},h)$ is a classical-message interaction with a quantum holder. The bank outputs a bit and sends that bit to the holder. An honest verification may consume the note.
\end{itemize}
The bank keeps only $\textsf{K}$ between sessions. It has no issuance table or spent-note list. Correctness requires an honestly minted note to pass one honest verification with probability $1-\negl(\lambda)$.

In the counterfeiting experiment, a \textsf{QPT} adversary starts with no notes and interacts with the bank in polynomially many sequential sessions. It may be malicious in every minting session and retain entanglement across all sessions. Let $\ell$ be the number of minting sessions started, including aborted sessions, and $w$ the number of accepting verification sessions. Security requires
\[
\Pr[w>\ell]\le\negl(\lambda).
\]
\end{definition}
Charging a started mint is the usual conservative accounting convention. The proof below also rules out more accepting verifications than \emph{completed issuances}: each accepting verification must refer to an issued header, and two acceptances for one header are already negligible. Verification is private because it requires $\textsf{K}$. No security claim is made for overlapping sessions or a coherent oracle for verification. The communication restriction concerns the bank--holder protocols; physically transferring a note between two holders still transfers its quantum state.

\subsection{Public semi-quantum money}
We use the public-key semi-quantum money setting of~\cite{RS,Shmueli}, with sequential minting sessions and classical certificates of destruction. Security in this subsection uses the quantum-advice model of Definition~\ref{def:advice}.

\begin{definition}[Public semi-quantum money]\label{def:publicmoney}
A scheme has classical key generation producing a secret bank key $\textsf{sk}$ and a public key $\textsf{pk}$. Minting is a classical-message interaction between the bank and a quantum user. An honest user obtains a classical header $h$, containing a serial and the note's public verification data, and a quantum register $\rho$. Public quantum verification takes $(\textsf{pk},h,\rho)$ and returns an acceptance bit and a residual register. A quantum holder can instead generate a classical destruction certificate $c$, checked by a classical public algorithm on $(\textsf{pk},h,c)$. Both checks include authentication of the header. For classical redemption, the bank accepts a valid certificate only if its serial has not already been redeemed, and records the serial as spent. The bank may retain classical state between sessions.

Correctness requires an honestly minted note to pass polynomially many successive honest public verifications with probability $1-\negl(\lambda)$. Honest certificate generation from such a note must produce a valid certificate with probability $1-\negl(\lambda)$.

In the counterfeiting experiment, a quantum adversary receives $\textsf{pk}$ and interacts with the bank in polynomially many sequential minting sessions, retaining its entire workspace between sessions. Let $q$ be the number of completed issuances. It outputs a polynomial-size list of purported quantum notes on pairwise disjoint registers, and optionally classical certificates with authenticated headers. It may also request classical redemption between or after minting sessions. Record each accepted redemption as a classical certificate output with its authenticated header.
The challenger checks the authenticity of every header and verifies each designated quantum register. It counts at most one valid certificate or accepted redemption for each serial, across both the recorded redemptions and the final outputs. Let $w$ be the number of accepting quantum registers plus the number of counted certificates. Security requires
\[
\Pr[w>q]\le\negl(\lambda).
\]
Repeated successful tests of the same retained quantum register do not count as distinct output notes.
\end{definition}

\begin{definition}[One-issuance experiments]\label{def:public-one}
The adversary is allowed only one minting session with the honest bank. It may be malicious throughout this session and retain arbitrary workspace. An aborted issuance causes failure. On completion, it receives the note's public verification key and may use it as often as its polynomial running time permits. The challenger always uses this issued key in the final checks. We consider two experiments:
\begin{enumerate}
\item In the two-note experiment, the adversary outputs two designated, disjoint quantum registers. It wins if both pass public verification. The registers may be entangled.
\item In the certificate experiment, the adversary outputs one designated quantum register and a classical certificate. It wins if the register passes public verification and the certificate is valid for the same issued key.
\end{enumerate}
One-issuance security requires both success probabilities to be negligible. These experiments concern a single issuance with its verification key supplied directly by the bank; authentication across multiple issuances is handled by the full scheme.
\end{definition}

\subsection{Delegation, qubit tests, and classical verification}
We recall blind delegation from~\cite{BK}, qubit certification from~\cite{BGKM}, and classical-verifier arguments for \textsf{QMA} from~\cite{BLM}. Security in this subsection uses the quantum-advice model above. Note that classical adversaries have classical advice only.

\begin{definition}[Blind delegation]\label{def:blind}
Fix a public polynomial-size quantum circuit $Q$ with a classical input $x$ and a quantum input register $V$. A blind delegation protocol uses classical messages between a \textsf{PPT} client holding $x$ and a \textsf{QPT} server holding $V$. The client outputs strings $(\boldsymbol u,\boldsymbol v)$ and the server outputs a register $W$, with $|\boldsymbol u|=|\boldsymbol v|$ equal to the number of output qubits. For honest parties, decrypting $W$ with the Pauli key $(\boldsymbol u,\boldsymbol v)$ gives a channel negligibly close to $Q(x,\cdot)$ in diamond norm. Here Pauli encryption maps $\rho$ to $X^{\boldsymbol u}Z^{\boldsymbol v}\rho Z^{\boldsymbol v}X^{\boldsymbol u}$, and decryption is its inverse. Diamond-norm closeness requires correctness even when $V$ is entangled with an external reference.

Blindness requires the final views of every malicious server to be computationally indistinguishable for any two equal-length client inputs $x_0,x_1$, with the same public circuit and the same initial server and reference state. The circuit and input lengths are public.
\end{definition}
This notion gives honest correctness and privacy of the client's classical input. Correctness against a malicious server is a separate property and is not part of this definition.

We state the qubit-certification criterion of~\cite[Definition~3.1 and Theorem~4.7]{BGKM} in our notation.
\begin{definition}[Certification of qubit measurements]\label{def:qubit}
Consider a classical-verifier protocol with a preparation stage followed by a uniform challenge $a\in\bits$ and a response $z\in\bits$. Fix a prover. Let $t$ be the preparation transcript and $\rho_t$ its state before the challenge. For each $a$, let $\{\Pi^0_{a,t},\Pi^1_{a,t}\}$ be the projective measurement that produces its response $z$. General measurements are included by adding registers initialized to zero to $\rho_t$; both measurements act on the same enlarged space. Define the response observables
\[
B_{a,t}=\Pi^0_{a,t}-\Pi^1_{a,t},\qquad
\{B_{0,t},B_{1,t}\}=B_{0,t}B_{1,t}+B_{1,t}B_{0,t}.
\]
The protocol certifies qubit measurements at value $\omega$ with linear robustness if every efficient prover accepted with probability at least $\omega-\varepsilon$ satisfies
\[
\mathop{\mathbb E}\limits_t\operatorname{Tr}\!\left[\{B_{0,t},B_{1,t}\}^{2}\rho_t\right]
\le C\varepsilon+\negl(\lambda)
\]
for an absolute constant $C$ and every $\varepsilon\ge0$. The expectation is over preparation transcripts. For ideal Pauli observables, $XZ+ZX=0$. The bound requires the prover's response observables to nearly satisfy this anticommutation relation on its state.
\end{definition}
This guarantee does not specify a particular state left after the test.

\begin{definition}[Classical verification of \textsf{QMA}]\label{def:verification}
Let $L=(L_{\mathrm{yes}},L_{\mathrm{no}})$ be a $\textsf{QMA}$ promise problem. A classical-verifier $(c,d)$ argument is a classical-message protocol between a \textsf{PPT} verifier and a \textsf{QPT} prover, both given $(1^\lambda,x)$, with the following properties. On every $x\in L_{\mathrm{yes}}$, the honest prover makes the verifier accept with probability at least $c(\lambda)$. On every $x\in L_{\mathrm{no}}$, every malicious prover makes it accept with probability at most $d(\lambda)+\negl(\lambda)$. We require $c-d\ge1/\operatorname{poly}(\lambda)$ and consider instance lengths polynomially bounded in $\lambda$.

Completeness asserts the existence of a polynomial-size witness supplied to the honest prover; this may include polynomially many copies of an underlying witness. All honest running times and communication are polynomial in $\lambda$ and $|x|$. Soundness is computational, so the protocol is an argument, rather than a proof against an unbounded prover.
\end{definition}

\subsection{Quantum Goldreich--Levin lemma}
We recall the quantum Goldreich--Levin lemma of Adcock and Cleve~\cite{AC}, in the auxiliary-state formulation of~\cite[Lemma~3.2]{BK}.
\begin{lemma}[Quantum Goldreich--Levin]\label{lem:qgl}
Fix $w\in\bits^N$ and a quantum state $\rho$. Suppose a quantum circuit, given $r\in\bits^N$ and $\rho$, outputs a bit $b$. Let
\[
\gamma=\mathop{\mathbb E}\limits_{r\gets\bits^N}\mathop{\mathbb E}\limits_b[(-1)^{b\oplus r\cdot w}].
\]
There is a quantum algorithm using one copy of $\rho$, one coherent execution of the circuit and its inverse, which outputs $w$ with probability at least $\gamma^2$.
\end{lemma}

\section{Remote State Preparation from NOVY}
We construct \textsf{RSP} from \textsf{TDOWP}s using NOVY interactive hashing.
\subsection{The NOVY property we use}
We first state the NOVY security property needed for \textsf{RSP}.
For a permutation $f:\bits^n\to\bits^n$, consider the following form of NOVY interactive hashing~\cite{NOVY}. For $i=1,\ldots,n-1$, a classical challenger samples
\[
h_i=0^{i-1}1r_i,\qquad r_i\gets\bits^{n-i},
\]
sends $h_i$, and receives a bit $c_i$. The equations
\begin{equation}\label{eq:ih}
h_i\cdot y=c_i\qquad(i\in[n-1])
\end{equation}
have exactly two solutions, denoted $y_0<y_1$ in lexicographic order. This follows because the rows $h_i$ are linearly independent.

The next lemma gives a keyed version of the unkeyed NOVY theorem of~\cite{DLMST}, obtained by averaging over the generated keys.
\begin{lemma}[Post-quantum NOVY, keyed form]\label{lem:novy}
Let $(\textsf{pk},\textsf{td})\leftarrow\Gen(1^\lambda)$ be generated by a \textsf{TDOWP} family. Given $\textsf{pk}$, no \textsf{QPT} participant in the experiment above can output $x_0,x_1$ with
\[
f_{\textsf{pk}}(x_0)=y_0,\qquad f_{\textsf{pk}}(x_1)=y_1
\]
except with negligible probability.
\end{lemma}
\begin{proof}
The unkeyed quantitative statement is Theorem~5 and Definition~14 of~\cite{DLMST}. Their reduction treats the permutation through its evaluation circuit. If the participant succeeds with probability at least $n^{-a}$, their inverter has success at least $49/(2^{21}n^{2a})$ and size polynomial in the participant's size and $n$, for any fixed positive integer $a$.

For completeness, suppose the keyed experiment has nonnegligible average success $\epsilon(\lambda)$. On an infinite set of parameters, $\epsilon(\lambda)\ge\lambda^{-c}$ for some constant $c$. Write $p_{\textsf{pk}}$ for success conditioned on $\textsf{pk}$. The set of keys for which $p_{\textsf{pk}}\ge\epsilon/2$ has probability at least $\epsilon/2$: otherwise $\mathop{\mathbb E}\limits[p_{\textsf{pk}}]<\epsilon/2+\epsilon/2=\epsilon$ (the same conclusion follows with non-strict inequalities).

Choose one fixed $a$ large enough that $n^{-a}\le\epsilon/2$ on those parameters. On input $(\textsf{pk},y)$, run the quantitative inverter with $\textsf{pk}$ supplied to the participant and with evaluation circuit $f_{\textsf{pk}}$. The reduction is uniform, its parameters do not depend on which keys are good, and it does not use $\textsf{td}$. On every good key it has inverse-polynomial success. Averaging over keys gives inverse-polynomial success in Definition~\ref{def:tdp}, a contradiction. Auxiliary state generated by the participant is carried through the same reduction.
\end{proof}

\subsection{The protocol}
We now give the \textsf{RSP} protocol from \textsf{TDOWP}s.

\begin{construction}[\textsf{RSP}]\label{con:rsp}
Let $(\Gen,f_{\textsf{pk}},f^{-1}_{\textsf{td}})$ be a \textsf{TDOWP} family. The sender and receiver proceed as follows.
\begin{enumerate}
\item The sender generates $(\textsf{pk},\textsf{td})\leftarrow\Gen(1^\lambda)$ and sends $\textsf{pk}$. The receiver prepares $2^{-n/2}\sum_x\ket{x}$.
\item For each $i\in[n-1]$, the sender samples and sends $h_i$ as above. The receiver appends a qubit in $\ket{0}$ and applies the reversible map
\[
\ket{x}\ket{0}\longmapsto\ket{x}\ket{h_i\cdot f_{\textsf{pk}}(x)}
\]
linearly to its current superposition. It uncomputes all temporary evaluation registers, measures the last qubit, and returns the outcome $c_i$. It keeps only its $x$ register.
\item Both parties compute the two solutions $y_0<y_1$ of~\eqref{eq:ih}. The sender outputs $x_b=f^{-1}_{\textsf{td}}(y_b)$ for $b\in\bits$. The receiver outputs its remaining register.
\end{enumerate}
\end{construction}

\begin{theorem}\label{thm:rsp}
Assuming \textsf{TDOWP}s, Construction~\ref{con:rsp} is perfectly correct, search-secure \textsf{RSP}.
\end{theorem}
\begin{proof}
After round $i$, the receiver's state is the uniform superposition over
\[
S_i=\{x:h_j\cdot f_{\textsf{pk}}(x)=c_j\text{ for every }j\le i\}.
\]
This holds initially, and measuring the newly computed response bit simply restricts the current uniform superposition to the indicated subset. The affine constraints have rank $i$. Since $f_{\textsf{pk}}$ is a permutation, $|S_i|=2^{n-i}$. At $i=n-1$, the set is exactly $\{x_0,x_1\}$. All amplitudes have the same positive phase, proving perfect correctness.

For security, take a malicious receiver that outputs both strings. A participant in the keyed NOVY experiment forwards the challenger's rows to that receiver and forwards its response bits back. At the end it orders the receiver's two outputs using their public images. Whenever the receiver succeeds, this participant violates Lemma~\ref{lem:novy}. The sender sends no trapdoor-dependent information in this protocol. Thus the simulation needs only $\textsf{pk}$, and the reduction is exact.
\end{proof}

The coherent protocol itself is the construction of~\cite{MY}. The new NOVY theorem is used only to upgrade its search security to quantum receivers. The domain condition ensures both that the receiver can prepare the initial uniform superposition and that each affine restriction has the claimed number of preimages.

\section{From the Prepared State to Oblivious State Preparation}
We apply the transformation of~\cite{BK} to obtain \textsf{OSP} from the preceding \textsf{RSP}.

\begin{construction}[\textsf{OSP}]\label{con:osp}
Let $(\Gen,f_{\textsf{pk}},f^{-1}_{\textsf{td}})$ be a \textsf{TDOWP} family, used in Construction~\ref{con:rsp}. The sender's input is $\beta\in\bits$.
\begin{enumerate}
\item Run Construction~\ref{con:rsp} with a fresh permutation key. Using the public pair $(y_0,y_1)$, the receiver obtains
\[
\frac{\ket{0,x_0}+\ket{1,x_1}}{\sqrt2}.
\]
\item The sender samples independent $r_0,r_1\gets\bits^n$ and sends both. The receiver appends one qubit using the reversible map
\[
\ket{b,x}\ket{0}\longmapsto\ket{b,x}\ket{r_b\cdot x}.
\]
It measures the branch and preimage registers in the Hadamard basis, sends the outcome $d=(d_0,d_X)\in\bits^{n+1}$, and keeps the last qubit.
\item The sender computes
\begin{align*}
b'&=(r_0\cdot x_0)\oplus(r_1\cdot x_1),\\
s&=\begin{cases}
r_0\cdot x_0,&b'=0,\\
d_0\oplus d_X\cdot(x_0\oplus x_1),&b'=1.
\end{cases}
\end{align*}
It sends $c=\beta\oplus b'$ and outputs $s$. The receiver applies $H^c$ to its remaining qubit and outputs it.
\end{enumerate}
\end{construction}

\begin{theorem}\label{thm:osp}
Assuming \textsf{TDOWP}s, Construction~\ref{con:osp} is perfectly correct and basis hiding.
\end{theorem}
\begin{proof}
This is the perfectly correct, phase-zero instance of the transformation in~\cite[Theorem~4.7 and Lemma~4.3]{BK}, applied to Theorem~\ref{thm:rsp} with the public branch label $[f_{\textsf{pk}}(x)=y_1]$.
\end{proof}
\subsection{Several sequential invocations}
We extend basis hiding to the repeated-input simulations used in the money proof. Invocations are \emph{sequential} if each finishes before the next begins. Each sender uses fresh randomness, while the receiver may retain its quantum state between invocations.
\begin{lemma}[Hiding a vector of repeated inputs]\label{lem:vector}
Assume \textsf{OSP} is basis hiding. Consider a polynomial-time simulation of sequential invocations with sender inputs $\beta_i$, where $\boldsymbol\beta\gets\bits^k$. Suppose the simulation uses $\boldsymbol\beta$ only to supply these inputs and to evaluate a final test. Neither its messages nor the test may use the senders' private output bits. Replacing all inputs by zero changes the test's acceptance probability negligibly.
\end{lemma}
\begin{proof}
Order the invocations and replace their inputs one at a time. For the changed invocation, the reduction samples $\boldsymbol\beta$ and simulates the remaining interaction. If the relevant coordinate is zero, the two hybrids coincide. If it is one, the hybrids differ by exactly the sender input in one \textsf{OSP} experiment. The reduction can run all other sender instances, keep the receiver's entire state, and evaluate the final test. It does not need the embedded sender's private output. For a uniform reduction, choose the changed position uniformly from a polynomial upper bound on the number of invocations. Unreached positions contribute zero. The signed differences telescope, so a nonnegligible difference between the endpoints gives a nonnegligible \textsf{OSP} distinguishing advantage divided by that bound. Thus the total difference is negligible. Missing invocations and public aborts stay in the experiment and cause no conditioning. After all inputs are zero, the original vector is independent of every simulated message and of the receiver's state.
\end{proof}

\section{The Money Scheme}
We construct memoryless private semi-quantum money from \textsf{OSP} and \textsf{PRF}s.
We first give the scheme for block parameters $k,L$, and then set
\begin{equation}\label{eq:parameters}
k=\lambda,\qquad L={\lceil\log_2(\lambda+1)\rceil^2},\qquad q_0=k+kL.
\end{equation}
Each note has $kL$ qubits. {With these parameters, a note has $O(\lambda\log^2\lambda)$ qubits.} The bank's verification string contains $k$ basis bits and $kL$ outcome bits, so it has length $q_0$.

Let $F^{\rm pad}$ and $F^{\rm tag}$ be independently keyed \textsf{PRF}s with types
\[
F^{\rm pad}_{\textsf{K}_p}:\bits^{2\lambda}\to\bits^{q_0},\qquad
F^{\rm tag}_{\textsf{K}_t}:\bits^{2\lambda+q_0}\to\bits^\lambda.
\]
They provide a simple classical encryption and authentication of the note's secret data. All concatenations below have these fixed lengths.

\begin{construction}[Memoryless private semi-quantum money]\label{con:money}
Use the \textsf{OSP} protocol of Construction~\ref{con:osp}, instantiated with a \textsf{TDOWP} family. Let $F^{\rm pad}$ and $F^{\rm tag}$ be independently keyed \textsf{PRF}s of the types above.
\begin{enumerate}
\item $\KeyGen(1^\lambda)$ generates independent \textsf{PRF} keys $\textsf{K}_p,\textsf{K}_t$ and outputs $\textsf{K}=(\textsf{K}_p,\textsf{K}_t)$.
\item $\Mint(\textsf{K})$ works as follows.
\begin{enumerate}[label=(\alph*)]
\item The bank samples $\boldsymbol\beta\gets\bits^k$.
\item For $i\in[k]$ and $j\in[L]$,  the bank and user run Construction~\ref{con:osp} with input $\beta_i$. {They run the $kL$ invocations sequentially in lexicographic order on $(i,j)$, with fresh randomness for each invocation.} The bank obtains $s_{ij}$ and an honest user obtains $Q_{ij}=H^{\beta_i}\ket{s_{ij}}$. If a session is abandoned or malformed, minting aborts.
\item Write $m=\boldsymbol\beta\|\boldsymbol s\in\bits^{q_0}$. The bank samples $u\gets\bits^{2\lambda}$, computes
\[
e=m\oplus F^{\rm pad}_{\textsf{K}_p}(u),\qquad
t=F^{\rm tag}_{\textsf{K}_t}(u\|e),
\]
and sends $h=(u,e,t)$. The user retains $(h,(Q_{ij})_{i,j})$. The bank discards all session data.
\end{enumerate}
\item $\Verify(\textsf{K},h)$ works as follows.
\begin{enumerate}[label=(\alph*)]
\item The holder sends $h$. The bank samples $\boldsymbol a\gets\bits^k$ and sends it, regardless of whether the header is valid.
\item An honest holder measures $Q_{ij}$ using the observable
\begin{equation}\label{eq:observable}
M_{a_i}=\frac{Z+(-1)^{a_i}X}{\sqrt2}
\end{equation}
and sends the outcome string $\boldsymbol z\in\bits^{kL}$.
\item The bank checks
$t=F^{\rm tag}_{\textsf{K}_t}(u\|e)$ and rejects if the check fails. Otherwise it recovers
$\boldsymbol\beta\|\boldsymbol s=e\oplus F^{\rm pad}_{\textsf{K}_p}(u)$ and accepts exactly when, for every $i\in[k]$,
\begin{equation}\label{eq:accept}
\bigl|\{j\in[L]:z_{ij}=s_{ij}\oplus a_i\beta_i\}\bigr|
\ge\frac{4L}{5}.
\end{equation}
It sends this single decision bit. 
\end{enumerate}
\end{enumerate}
\end{construction}
{Each preparation uses $n-1$ NOVY challenge--response rounds and a constant number of additional messages, where $n$ is the permutation input length. Minting therefore takes $\Theta(kLn)$ communication rounds, and the holder must preserve the qubits already prepared while the remaining invocations run.}

\subsection{Correctness}
We bound the rejection probability of an honestly minted note.
\begin{lemma}\label{lem:complete}
With perfectly correct \textsf{OSP}, an honest note is accepted with probability at least
\[
1-k\exp\bigl(-2(\omega-4/5)^2L\bigr),\qquad
\omega=\cos^2(\pi/8)=\frac12+\frac{1}{2\sqrt2}.
\]
For parameters~\eqref{eq:parameters}, the failure probability is {negligible. More generally, this holds for polynomially bounded $k,L$ whenever $L/\log\lambda\to\infty$.}
\end{lemma}
\begin{proof}
Honest outcomes are independent and have success probability $\omega$ by the calculation in~\cite[proof of Theorem~6.5]{BK}, so Hoeffding's inequality and a union bound give the claim{ for every $L\ge1$}. {For a target honest rejection probability $\delta\in(0,1)$, it suffices to take $L\ge \ln(k/\delta)/(2(\omega-4/5)^2)$.}
\end{proof}

\subsection{What two accepted answers reveal}
We show that two accepted answers to different challenges determine the block's basis bit.
\begin{lemma}[Recovering a basis bit]\label{lem:decode}
Fix any $\beta_i\in\bits$ and $\boldsymbol s_i\in\bits^L$. Suppose two answer strings $\boldsymbol z_i,\boldsymbol z'_i$ satisfy~\eqref{eq:accept} for challenges $a_i\ne a'_i$. Then
\[
\Maj_{j\in[L]}(z_{ij}\oplus z'_{ij})=\beta_i.
\]
\end{lemma}
\begin{proof}
Each answer is correct on at least $4L/5$ coordinates. Their correct-coordinate sets intersect on at least $3L/5>L/2$ coordinates. On every coordinate in that intersection,
\[
z_{ij}\oplus z'_{ij}
=(s_{ij}\oplus a_i\beta_i)\oplus(s_{ij}\oplus a'_i\beta_i)
=\beta_i.
\]
Hence a strict majority equals $\beta_i$.
\end{proof}
This lemma is deterministic. It makes no independence assumption about a counterfeiter's states, answers, or measurement outcomes.

\section{Security Against Adaptive Counterfeiting}
We prove counterfeiting security for polynomially many sequential minting and adaptive verification sessions.
\begin{theorem}\label{thm:money}
Assume Construction~\ref{con:osp} is basis hiding and $F^{\rm pad},F^{\rm tag}$ are \textsf{PRF}s. Then Construction~\ref{con:money}, with parameters~\eqref{eq:parameters}, is memoryless private semi-quantum money.
\end{theorem}
We give the proof in two steps. First, classical cryptographic hybrids remove the secret data from the header $h=(u,e,t)$. Then a guessing reduction allows us to apply \textsf{OSP} hiding without answering verification queries using the target note's unknown secret data.

\subsection{Replacing headers by random strings}
We replace the encrypted headers by random strings and keep the verification data in a table used only in the proof.
Fix a \textsf{QPT} counterfeiter $\A$. Let $M$ and $V$ be polynomial upper bounds on its numbers of minting and verification sessions. If $M=0$ or $V<2$, the duplicated-note part below is unnecessary. We may otherwise increase the bounds so $M\ge1$ and $V\ge2$.

Define a table experiment $\mathsf{Tab}$ as follows. It executes all \textsf{OSP} instances honestly. On a completed mint, it samples a nonce $u$ as in the real scheme, but chooses $e\gets\bits^{q_0}$ independently. It uses a random function $T$ for tags, sends $(u,e,T(u\|e))$, and stores
\[
(u,e)\longmapsto(\boldsymbol\beta,\boldsymbol s).
\]
If a mint repeats a previously issued nonce, the experiment aborts and the counterfeiter loses. In verification it always sends a fresh uniform challenge. It rejects a bad tag or an unissued pair $(u,e)$. For an issued pair and its correct tag, it uses the table entry to check~\eqref{eq:accept}. This table exists only in the proof.

\begin{lemma}\label{lem:headers}
Assume $F^{\rm pad},F^{\rm tag}$ are \textsf{PRF}s. The real counterfeiting probability is at most the counterfeiting probability in $\mathsf{Tab}$ plus
\[
\negl(\lambda)+\frac{V}{2^\lambda-V}+\binom M2\,2^{-2\lambda},
\]
for all sufficiently large $\lambda$.
\end{lemma}
\begin{proof}
\emph{Hybrid $\Hyb_0$.} This is the real experiment.

\emph{Hybrid $\Hyb_1$.} Replace $F^{\rm pad}$ and $F^{\rm tag}$ by independent random functions $P,T$. Two \textsf{PRF} hybrids change the winning probability negligibly. The reductions are easy since they just need to run the bank and counterfeiter and make only classical oracle queries, including queries needed to check verification attempts.

\emph{Hybrid $\Hyb_2$.} Reject every verification header whose pair $(u,e)$ was not previously issued, even if its tag happens to be correct. Until the first correct tag on such a pair, the only information about its random tag consists of previous failed guesses. After at most $V$ guesses, any next proposed tag is correct with probability at most $1/(2^\lambda-V)$. Tags on other pairs are independent. A union bound gives probability at most $V/(2^\lambda-V)$ for any such event. 

In $\Hyb_2$, implement the new rejection before evaluating $P$ on an unissued pair. Thus previous failed attempts involving a future nonce reveal nothing about its pad.

\emph{Hybrid $\Hyb_3$.} Abort on a repeated mint nonce. There are at most $M$ independent $2\lambda$-bit nonce samples, so the probability of a collision is at most $\binom M2 2^{-2\lambda}$. 

In $\Hyb_3$, store each issued pair's true $(\boldsymbol\beta,\boldsymbol s)$ and use that record instead of evaluating $P$ during verification. Since issued nonces are distinct, this change is exact. 

For each new nonce in $\Hyb_3$, $P(u)$ is a fresh, unexposed uniform string. The message $m=\boldsymbol\beta\|\boldsymbol s$ has already been fixed. Consequently $e=m\oplus P(u)$ is exactly uniform and independent of $m$ and the counterfeiter's residual state. We can sample $e$ directly and retain $m$ only in the verification table. Continue to use the same random-function table $T$, including any entries created by prior guesses. This gives exactly $\mathsf{Tab}$. By the triangle inequality, summing the preceding bounds proves the lemma.
\end{proof}

\subsection{Guessing two successful attempts}
We simulate adaptive feedback by guessing a duplicated note and the positions of its first two accepting verifications.
In $\mathsf{Tab}$, every accepting verification uses a previously issued pair. If $w>\ell$, some issued pair has two accepting verifications. Let $\mathsf{Dup}$ denote this duplication event and write
\[
\epsilon=\Pr_{\mathsf{Tab}}[\mathsf{Dup}].
\]
Mint sessions are numbered from $1$ to $M$, counting aborted sessions. For each issued pair, number its \emph{eligible attempts}: verification sessions that present this pair and its correct tag. Bad tags and other pairs are not eligible attempts for this note. There are at most $V$ eligible attempts for any note.

Consider the following simulation $\mathsf{Guess}$.
\begin{enumerate}
\item Independently choose $J\gets[M]$ and a uniform pair $P_0<Q_0$ from $[V]$. The target is the note, if any, issued by mint session $J$. We guess the positions $P_0$ and $Q_0$ of the target note's first two accepting verification attempts so that, when these guesses are correct, we can reproduce the bank's feedback up to the second answer without knowing the target note's private output labels.
\item Execute $\mathsf{Tab}$ for every mint and every non-target verification. For the target, issue the same type of random header, but do not use its private output string $\boldsymbol s$ to answer any verification.
\item On the target's eligible attempts, send fresh uniform challenges and give rejection feedback, except that attempt $P_0$ receives acceptance feedback. Represent a malformed answer or an abandoned attempt by $\bot$ and reject such attempts. Stop when attempt $Q_0$ finishes or is abandoned. No decision for that last attempt is needed. Ineligible attempts still receive rejection as in $\mathsf{Tab}$.
\item If the target is never issued, either selected attempt is absent, or either selected answer is $\bot$, output failure. Otherwise let $(\boldsymbol a,\boldsymbol z)$ and $(\boldsymbol a',\boldsymbol z')$ be the selected challenges and answers. Set
\[
D=\{i\in[k]:a_i\ne a'_i\},\qquad
\widehat\beta_i=\Maj_{j\in[L]}(z_{ij}\oplus z'_{ij})\quad(i\in D).
\]
Output success when both answers have the prescribed length and
$\widehat\beta_i=\beta_i$ for every $i\in D$.
\end{enumerate}
Use any fixed convention for a tie in $\Maj$. Lemma~\ref{lem:decode} guarantees that no tie occurs when both selected answers pass. The final test uses the original basis vector, but never uses the target's outcome string.

\begin{lemma}\label{lem:guess}
Let $\epsilon$ be the probability that some issued note receives two accepting verifications in $\mathsf{Tab}$. Then the success probability of $\mathsf{Guess}$ is at least
\[
\frac{\epsilon}{M\binom V2}.
\]
\end{lemma}
\begin{proof}
Fix an execution of $\mathsf{Tab}$ in which $\mathsf{Dup}$ occurs, including its classical randomness and measurement outcomes. Select the duplicated note with the smallest mint-session index. Let $j^*$ be that index and let $p^*<q^*$ be the ordinals of its first two accepting eligible attempts. Independent guesses satisfy
\[
(J,P_0,Q_0)=(j^*,p^*,q^*)
\]
with probability $1/(M\binom V2)$.

When these guesses are correct, all target attempts before $p^*$ reject, attempt $p^*$ accepts, and the target attempts strictly between $p^*$ and $q^*$ reject. These are exactly the decisions supplied by $\mathsf{Guess}$. All other messages, operations, and feedback are the same as in $\mathsf{Tab}$. For these fixed guesses, the execution up to receipt of the answer at $q^*$ therefore has the same probability in both simulations. The counterfeiter also has the same quantum state at each step of this execution. 

In these executions, both selected answers satisfy the bank's acceptance condition~\eqref{eq:accept} for the target note. For every $i\in D$, the two challenges differ, so Lemma~\ref{lem:decode} gives $\widehat\beta_i=\beta_i$. Thus $\mathsf{Guess}$ outputs success. Summing the probabilities of these executions and including the probability of correct guesses gives the claimed bound. 
\end{proof}

\subsection{Hiding the target basis vector}
We now show that copying a single banknote involves breaking \textsf{OSP}. 

\begin{lemma}\label{lem:bound}
Assume the \textsf{OSP} protocol is basis hiding. The success probability of $\mathsf{Guess}$ is at most
\[
\left(\frac34\right)^k+\negl(\lambda).
\]
\end{lemma}
\begin{proof}
Replace the target note's $kL$ \textsf{OSP} inputs by zero, one invocation at a time. Lemma~\ref{lem:vector} applies and tells us that the success probability changes negligibly with this change.

In the resulting experiment, the original target vector $\boldsymbol\beta$ is uniform and independent of the counterfeiter's whole interaction. Pre-sample independent uniform vectors $\boldsymbol a,\boldsymbol a'\in\bits^k$ and use them as the challenges at the two selected attempts, if those attempts occur. This does not change the distribution: neither vector is used or revealed before its designated attempt. Set $D=\{i:a_i\ne a'_i\}$ even in executions where an attempt is missing.

Condition on $\boldsymbol a,\boldsymbol a'$ and on the rest of the simulated transcript and final decoding outcomes, but not on $\boldsymbol\beta$. The simulation has never used that original vector, so it remains uniform. Therefore, the probability that all decoded bits equal $\boldsymbol\beta_D$ is $2^{-|D|}$. Otherwise the final test fails. Thus its success probability is at most
\begin{align*}
\mathop{\mathbb E}\limits_{\boldsymbol a,\boldsymbol a'}[2^{-|D|}]
&=\prod_{i=1}^k\left(\Pr[a_i=a'_i]+\frac12\Pr[a_i\ne a'_i]\right)\\
&=\left(\frac12+\frac14\right)^k=\left(\frac34\right)^k.
\end{align*}
\end{proof}

\begin{proof}[Proof of Theorem~\ref{thm:money}]
Correctness follows from Lemma~\ref{lem:complete} with the parameters
in~\eqref{eq:parameters}. The bank is memoryless because it keeps only
its fixed secret key between sessions.

For security, let $M$ and $V$ be polynomial bounds on the numbers of
minting and verification sessions. In the table experiment, every
accepting verification uses an issued header. Thus, if counterfeiting
succeeds, some issued header is accepted twice. By
Lemma~\ref{lem:guess}, $\mathsf{Guess}$ succeeds whenever it guesses
the minting session for that header and its first two accepting
attempts. Hence
\[
\Pr_{\mathsf{Tab}}[\text{counterfeiting}]
\le M\binom{V}{2}\Pr[\mathsf{Guess}\text{ succeeds}].
\]
Since $k=\lambda$, Lemma~\ref{lem:bound} makes the right-hand side
negligible.

Finally, Lemma~\ref{lem:headers} bounds the real counterfeiting
probability by the table-experiment probability plus a negligible
term. This term accounts for replacing the two \textsf{PRF}s by
random functions, guessing a valid tag for an unissued header, and
repeating a minting nonce. The real counterfeiting probability is
therefore negligible.
\end{proof}

\section{Direct Applications}\label{sec:applications}
We apply existing \textsf{OSP} compilers to obtain blind delegation, qubit certification, and classical-verifier arguments for \textsf{QMA}~\cite{BK,BGKM,BLM}.
Throughout this section, assume a \textsf{TDOWP} secure with quantum advice, as in Definition~\ref{def:advice}. This matches the adversary models in the compiler results we use. {For the state-preparation protocols in this section, replace a malformed or missing receiver message by the all-zero string of the prescribed length. The sender therefore always completes preparation.} 

\subsection{The \textsf{OSP} interface with quantum advice}
We check that the state-preparation protocols meet the quantum-advice security required by the compilers.
\begin{lemma}\label{lem:adviceosp}
Assuming \textsf{TDOWP}s secure with quantum advice, the \textsf{RSP} and \textsf{OSP} protocols of Theorems~\ref{thm:rsp} and~\ref{thm:osp} are secure against polynomial-size quantum circuit families with quantum advice.
\end{lemma}
\begin{proof}
The reduction in the proof of Theorem~\ref{thm:rsp} also applies to adversaries with quantum advice. An adversary that outputs both \textsf{RSP} preimages directly wins the keyed NOVY experiment with the same advice. {The inverter of~\cite[Theorem~5]{DLMST} permits arbitrary quantum advice. Applying it and averaging over keys as in Lemma~\ref{lem:novy} gives an inverter with the same advice, contradicting the assumed one-wayness.}

The reduction of~\cite[Theorem~4.7 and Lemma~4.3]{BK} converts any adversary that breaks \textsf{OSP} basis hiding into an adversary that breaks \textsf{RSP} search security. This reduction also works with quantum advice, since its extraction step allows an arbitrary auxiliary quantum state~\cite[Lemma~3.2]{BK}. Thus the \textsf{RSP} security established above implies \textsf{OSP} security in the same model.
\end{proof}

\subsection{Blind delegation}
We obtain blind delegation by applying the compiler of~\cite{BK} to our \textsf{OSP}.
\begin{corollary}\label{cor:blind}
Assume \textsf{TDOWP}s secure with quantum advice. Then blind delegation exists for every public polynomial-size quantum circuit. The client is classical and all communication is classical.
\end{corollary}
\begin{proof}
Apply~\cite[Corollary~6.12]{BK} to the \textsf{OSP} of Lemma~\ref{lem:adviceosp}, using the message convention above.
\end{proof}

\subsection{Qubit certification}
The single-qubit test underlying our money verification also certifies measurements. Put
\[
\omega=\cos^2(\pi/8)=\frac12+\frac{1}{2\sqrt2}.
\]
The classical verifier chooses $\beta\gets\bits$ and runs \textsf{OSP} with input $\beta$, obtaining $s$. It then sends $a\gets\bits$, receives a bit $z$, and accepts exactly when
\begin{equation}\label{eq:qubittest}
z=s\oplus a\beta.
\end{equation}
Use the message convention above during preparation, and interpret an invalid final answer as zero. 

\begin{corollary}\label{cor:qubit}
Assume \textsf{TDOWP}s secure with quantum advice. The test~\eqref{eq:qubittest} has honest acceptance probability $\omega$, up to gate-approximation error. Every efficient classical prover has acceptance probability at most $3/4+\negl(\lambda)$, and every efficient quantum prover has acceptance probability at most $\omega+\negl(\lambda)$. It certifies qubit measurements at value $\omega$ with linear robustness.
\end{corollary}
\begin{proof}
An honest prover measures $H^\beta\ket{s}$ with the observable~\eqref{eq:observable}. The calculation in Lemma~\ref{lem:complete} gives acceptance probability $\omega$.

The XOR of the two correct answers equals the basis bit $\beta$,
which is computationally hidden by Lemma~\ref{lem:adviceosp}.
The quantum upper bound and qubit-certification guarantee therefore
follow from~\cite[Theorems~4.4 and~4.7]{BGKM}.

For completeness, the classical bound has a direct proof. A classical prover can copy its state after preparation and produce answers $z_0,z_1$ for both challenges. If its acceptance probability is $p$, the probability that both answers are correct is at least $2p-1$, by the union bound. In that event $z_0\oplus z_1=\beta$. Basis hiding bounds the success of this predictor by $1/2+\negl(\lambda)$. Hence $p\le3/4+\negl(\lambda)$.
\end{proof}

\subsection{Classical verification of \textsf{QMA}}
We obtain a classical-verifier argument for \textsf{QMA} by applying the compiler of~\cite{BLM} to our \textsf{OSP}.
\begin{corollary}[\textsf{QMA} verification]\label{cor:qma}
Assume \textsf{TDOWP}s secure with quantum advice. Every \textsf{QMA} promise problem has a classical-verifier argument with polynomially many rounds, completeness $1-\negl(\lambda)$, and negligible soundness error. The honest \textsf{QPT} prover is supplied a polynomial-size quantum witness.
\end{corollary}
\begin{proof}
Apply~\cite[Theorem~54]{BLM} to the interactive \textsf{OSP}
protocol of Lemma~\ref{lem:adviceosp}, which is secure against
adversaries with quantum advice. Sequential repetition with
fresh verifier randomness and fresh witness copies, as in the
proof of~\cite[Theorem~55]{BLM}, gives negligible completeness
and soundness errors while retaining polynomially many rounds
and a polynomial-size witness.
\end{proof}

The \textsf{QMA} argument here is not claimed to be succinct: its communication and the verifier's work may grow polynomially with the instance size. The succinct compiler in~\cite{BLM} additionally assumes collapsing hash functions. We do not invoke that compiler.

\section{Publicly Verifiable Semi-Quantum Money}
\label{sec:publicmoney}

We extend the construction to public verification under a stronger security
assumption on the \textsf{TDOWP}. Our starting point is the public-key
semi-quantum money construction of Shmueli~\cite{Shmueli}. We keep its coset
states and public verification procedure. We replace its quantum homomorphic
evaluation by the interactive blind delegation of Corollary~\ref{cor:blind}.
The security proof adapts the subspace-hiding and guessing argument
of~\cite[Section~5]{Shmueli}. Minting now uses polynomially many rounds.
Verification is a local quantum computation using a classical public key.

\subsection{Assumptions and quantitative blindness}

We use the quantum-advice model of Definition~\ref{def:advice}.
The \textsf{TDOWP} domain length remains $n=n(\lambda)$, with $n\ge\lambda$.
We assume subexponential \textsf{TDOWP}s as in Definition~\ref{def:public-subexp}, with security exponent $a\in(0,1)$.
We also assume \textsf{iO} for classical circuits
secure against polynomial-size quantum circuits with quantum advice.
Its correctness is exact, and circuits are padded to a common polynomial
size whenever indistinguishability is invoked. Its security need not be subexponential.

\begin{lemma}[Quantitative blindness]\label{lem:public-blind}
Assuming subexponential \textsf{TDOWP}s, for every constant $b\in(0,a)$,
the blind delegation protocol of Corollary~\ref{cor:blind} has distinguishing
advantage at most $2^{-\lambda^b}$ against every polynomial-size
quantum-advice server, for all sufficiently large $\lambda$.
\end{lemma}
\begin{proof}
We record the quantitative dependence in the reductions used earlier.
First consider an unkeyed NOVY participant with success at least $1/K$,
where $K\ge1$ is a power of two and $2\log_2 K+22<n$.
In the proof of~\cite[Theorem~5 and Appendix~E]{DLMST}, replace $n^\kappa$
by $K$ and use
\[
 R=n-\lceil2\log_2 K+21\rceil,
 \qquad N=2^{n-R}/4,
 \qquad
 \varepsilon=\frac{1}{8NK},
 \quad \delta=\frac{1}{256N^2K^2},
 \quad T=16N^2K.
\]
Their finite-parameter estimates give inversion probability at least
$49/(2^{21}K^2)$ and circuit size polynomial in $n$, the participant's
size, and $K$. Indeed,
$2^{21}K^2\le2^{n-R}<2^{22}K^2$; the error terms in their Lemma~14
sum to at most $1/(2K)$; and their recording procedure uses
$O(NT\varepsilon^{-1}\log(1/\delta))$ invocations of polynomial-size
circuits. These estimates do not require $K$ to be polynomial.
The inverter uses one copy of the participant's auxiliary state.

If a keyed NOVY participant has average success at least $\epsilon$, keys with
conditional success at least $\epsilon/2$ occur with probability at least
$\epsilon/2$. Apply the preceding inverter with
$K=2^{\lceil\log_2(2/\epsilon)\rceil}$ on every key, so that
$2/\epsilon\le K<4/\epsilon$. Whenever $\log(1/\epsilon)=o(n)$, it has average success
$\Omega(\epsilon^3)$ and size polynomial in $\lambda$, the participant's
size, and $1/\epsilon$. It needs no trapdoor. This is the quantitative
version of the averaging argument in Lemma~\ref{lem:novy}.

The reduction from \textsf{RSP} search security to keyed NOVY is exact.
The one-copy Goldreich--Levin reduction in
\cite[Theorem~4.7 and Lemma~4.3]{BK} converts \textsf{OSP} distinguishing
advantage $\alpha$ into \textsf{RSP} search success
$\Omega(\alpha^2)$, with polynomial overhead. Averaging over preparation
transcripts preserves this bound by convexity of the square.
Finally, the blind-delegation compiler
of~\cite[Theorem~6.11 and Corollary~6.12]{BK} loses only a polynomial
factor in distinguishing advantage. Its hybrids replace encrypted-phase
inputs in reverse order. Thus the embedded invocation's private output
is not needed to simulate later messages.

Suppose a polynomial-size server had blind-delegation advantage greater
than $2^{-\lambda^b}$ on infinitely many parameters. These reductions
would give a keyed NOVY participant with success
$\epsilon\ge2^{-O(\lambda^b)}$. The resulting inverter has size
$2^{O(\lambda^b)}$ and success $2^{-O(\lambda^b)}$.
Since $b<a$ and $n\ge\lambda$, the parameter condition above holds,
the size is less than $2^{\lambda^a}$, and the success is greater than
$2^{-\lambda^a}$ for sufficiently large parameters in this set.
This contradicts Definition~\ref{def:public-subexp}.
All reductions retain the given advice; none prepares or copies it.
\end{proof}

The bound also applies when a distinguisher samples the two candidate
inputs together with auxiliary classical data and retains those data
for its final test. Indeed, a violation on infinitely many parameters would, by averaging,
give fixed candidate inputs and retained auxiliary data with at least
the same signed advantage at those parameters. Hardwire these inputs
and data into a nonuniform server. Any conditional quantum auxiliary
state is allowed as polynomial-qubit advice. In particular, the final test may know
the candidate subspace. It may not use the challenged client's private
output keys.

\subsection{The construction}

Set $d=2\lambda$. Addition and inner products on $\mathbb F_2^d$ are
over $\mathbb F_2$. For a subspace $S\subseteq\mathbb F_2^d$ and
$\boldsymbol x,\boldsymbol z\in\mathbb F_2^d$, write
\[
 \ket{S_{\boldsymbol x,\boldsymbol z}}
 =\frac{1}{\sqrt{|S|}}\sum_{\boldsymbol u\in S}
   (-1)^{\boldsymbol z\cdot\boldsymbol u}
   \ket{\boldsymbol u+\boldsymbol x}.
\]
This is the Pauli encryption $X^{\boldsymbol x}Z^{\boldsymbol z}\ket S$.
For an affine space $A$, let $C_A$ be its classical membership circuit.

We first describe one issuance, with an authenticated verification key.
We give the authentication and the multiple-issuance experiment below.

\begin{construction}[Publicly verifiable issuance]\label{con:publicmoney}
The bank and holder proceed as follows.
\begin{enumerate}
\item The bank samples a uniformly random $\lambda$-dimensional subspace
$S\subseteq\mathbb F_2^d$. It computes a full-rank matrix $M_S$ whose
rows form a basis for $S$.
\item They run blind delegation for the fixed public quantum circuit
$Q$ that maps a full-rank matrix $M$ to the uniform superposition over
its row span. The bank is the client with private input $M_S$. At the end, the bank obtains
$(\boldsymbol x,\boldsymbol z)$ and the honest holder obtains a register
whose average trace distance from $\ket{S_{\boldsymbol x,\boldsymbol z}}$
is negligible.
\item The bank sends
\[
 \mathsf{pk}=(O_0,O_1),\qquad
 O_0\leftarrow\textsf{iO}(C_{S+\boldsymbol x}),\qquad
 O_1\leftarrow\textsf{iO}(C_{S^\perp+\boldsymbol z}).
\]
 The holder keeps $\mathsf{pk}$ and its quantum register.
\end{enumerate}
To verify a state $\rho$, compute $O_0$ coherently into an ancilla and
measure that ancilla. Reject unless the outcome is one. Uncompute
the membership computation, apply $H^{\otimes d}$, and repeat this
check with $O_1$. If this check also succeeds, uncompute it, apply
$H^{\otimes d}$ again, and accept with the remaining state. 
\end{construction}

The circuit $Q$ is the same subspace-generation circuit used
in~\cite[Section~4]{Shmueli}. Gaussian elimination and reversible
linear algebra give a polynomial-size implementation. The bank and
holder exchange only classical messages. Note that the bank needs to sign \textsf{pk} with a signature scheme and any verification attempt needs to verify this public key with the signature scheme before proceeding. We omit this part for simplicity.

\paragraph{Classical certificates.}
The holder can destroy an honest note by measuring it in the computational
basis and returning the outcome $\boldsymbol c$. Its certificate is valid
if $O_0(\boldsymbol c)=1$. We prove that a holder cannot produce a valid
certificate and retain an accepting quantum note for the same issuance.
Redeeming a certificate requires marking the corresponding serial number
as spent. Repeated copies of the same classical certificate are not
counted as separate banknotes or separate redemptions.

\begin{lemma}[Projective verification]\label{lem:public-projector}
For the issued key in Construction~\ref{con:publicmoney}, the accepting
operation is the rank-one projector
$P_{S,\boldsymbol x,\boldsymbol z}
=\ket{S_{\boldsymbol x,\boldsymbol z}}
\bra{S_{\boldsymbol x,\boldsymbol z}}$.
\end{lemma}
\begin{proof}
This is the coset-state verification of~\cite[Lemma~4.1]{Shmueli}.
For clarity, let
$\Pi_A=\sum_{\boldsymbol u\in A}\ket{\boldsymbol u}\bra{\boldsymbol u}$.
The accepting operation is
$H^{\otimes d}\Pi_{S^\perp+\boldsymbol z}H^{\otimes d}
\Pi_{S+\boldsymbol x}$.
For a computational-basis vector $\ket{\boldsymbol v}$, the second
factor first requires $\boldsymbol v\in S+\boldsymbol x$.
The matrix element of the first factor between
$\boldsymbol u$ and $\boldsymbol v$ is
\[
 2^{-d}\sum_{\boldsymbol w\in S^\perp+\boldsymbol z}
 (-1)^{\boldsymbol w\cdot(\boldsymbol u+\boldsymbol v)}
 =\frac{\mathbf1[\boldsymbol u+\boldsymbol v\in S]}{|S|}
   (-1)^{\boldsymbol z\cdot(\boldsymbol u+\boldsymbol v)}.
\]
These are exactly the matrix elements of
$P_{S,\boldsymbol x,\boldsymbol z}$.
\end{proof}

Consequently, an honest note is accepted with probability
$1-\negl(\lambda)$. After any successful verification, the note is
exactly $\ket{S_{\boldsymbol x,\boldsymbol z}}$ and is unentangled with
other registers. It passes subsequent verifications and produces a valid
classical certificate with probability one.

\subsection{Security of one issuance}

We prove security of Construction~\ref{con:publicmoney} in the two
one-issuance experiments of Definition~\ref{def:public-one}. The adversary
may use the public obfuscations coherently throughout its computation.

\paragraph{Subspace hiding.}
We use the subspace-hiding property of
\textsf{iO}~\cite[Lemma~3.1]{Shmueli}. Given a subspace $S$ of dimension
at most $d-r$, where $r=\lceil d^\gamma\rceil$ for a constant
$\gamma\in(0,1)$, an obfuscation of $C_S$ is computationally
indistinguishable from an obfuscation of $C_T$, where $T$ is a uniformly
random $(d-r)$-dimensional superspace of $S$.
The lemma uses an injective \textsf{OWF} in addition to \textsf{iO}.
A permutation from our \textsf{TDOWP} family
provides this ingredient: sample its public key independently and
discard the trapdoor. The trapdoor is not included in an obfuscated circuit.
The lemma's proof applies unchanged to this keyed formulation.
To match its hidden-point input length $t\ge r$, choose a smaller
security parameter $\ell$ with $n(\ell)\le t$ and
$\ell=t^{\Omega(1)}$, using the polynomial upper bound on $n(\ell)$.
For $|\boldsymbol u|=n(\ell)$ and
$|\boldsymbol u|+|\boldsymbol v|=t$, use the injective map
$(\boldsymbol u,\boldsymbol v)\mapsto
(f_{\textsf{pk}}(\boldsymbol u),\boldsymbol v)$ with
$(\textsf{pk},\textsf{td})\leftarrow\Gen(1^\ell)$ and discard the trapdoor.
Since $t\ge d^\gamma$, polynomial-size attacks in $\lambda$ remain
polynomial-size in $\ell$. Thus ordinary quantum one-wayness suffices
for this part of the proof.

\begin{theorem}[Security of one issuance]\label{thm:public-one}
Assume \textsf{iO} and subexponential \textsf{TDOWP}s.
Construction~\ref{con:publicmoney} has one-issuance security.
\end{theorem}
\begin{proof}
Fix either one-issuance experiment and a counterfeiter. Let $p_0$ be
its success probability in the original experiment.

Recall that $\lambda$ is the security parameter, $d=2\lambda$, and
$a\in(0,1)$ is the security exponent of the subexponential \textsf{TDOWP}.
The bank samples a uniformly random $\lambda$-dimensional subspace
$S\subseteq\mathbb F_2^d$ and obtains private strings
$\boldsymbol x,\boldsymbol z\in\mathbb F_2^d$ from delegation.
All vector additions below are over $\mathbb F_2$, and $S^\perp$
denotes the orthogonal complement of $S$.
Choose constants $0<\gamma<b<a$, and put
$r=\lceil d^\gamma\rceil$ and $\nu=2^{-\lambda^b}$.
Here $r$ is the codimension of the larger spaces used below, and
$\nu$ is the bound on the blindness distinguishing advantage.
For sufficiently large $\lambda$, $r<\lambda$.

\paragraph{Enlarging the public membership circuits.}
First, let the bank and holder complete the blind delegation protocol.
We replace the public key while changing the counterfeiting probability
by at most a negligible amount.
Before the bank sends the public verification key, sample independent
uniform subspaces $T_0\supseteq S$ and $T_1\supseteq S^\perp$,
each of dimension $d-r$, conditioned on $S$.
Give the counterfeiter a modified public verification key whose two
obfuscated circuits check membership in $T_0+\boldsymbol x$ and
$T_1+\boldsymbol z$.
The experiment's final success test still uses the original projectors
and certificate predicate for $S+\boldsymbol x$ and
$S^\perp+\boldsymbol z$.

The subspace-hiding result above makes each circuit replacement
computationally indistinguishable. Its guarantee also holds with the
data and quantum state produced before the larger spaces are sampled.
For the first shifted space, write the membership test as
$\boldsymbol u+\boldsymbol x\in S$, where
$\boldsymbol u\in\mathbb F_2^d$ is the circuit's input.
Applying \textsf{iO} to equivalent circuit implementations then gives
the same hiding guarantee. The second circuit is handled in the same way.
Two applications of subspace hiding therefore change the success
probability by at most $\mu_1(\lambda)$, for a negligible function $\mu_1$.

Let $B_0,B_1\in\mathbb F_2^{r\times d}$ have rows forming bases of
$T_0^\perp,T_1^\perp$, respectively.
Set $\boldsymbol y_0=B_0\boldsymbol x$ and
$\boldsymbol y_1=B_1\boldsymbol z$, both in $\bits^r$.
By \textsf{iO}, we can replace the two circuits by padded circuits
checking
\[
 B_0\boldsymbol u=\boldsymbol y_0,
 \qquad B_1\boldsymbol u=\boldsymbol y_1,
\]
respectively. These have exactly the same functionality.
Let $p_1$ be the counterfeiting probability after these circuit
replacements, still evaluated using the original success test.
Let $\mu(\lambda)$ be a negligible bound on the total change in this
probability, including both subspace hiding and the replacements by
equivalent circuits. Then
\[
 p_1\ge p_0-\mu(\lambda).
\]

\paragraph{Removing the private output keys.}
Write $W=T_1^\perp$, so $W\subseteq S\subseteq T_0$ and $\dim W=r$.
We show that successful counterfeiting allows us to extract a vector in
$S\setminus W$ without using $\boldsymbol x,\boldsymbol z$.
When the counterfeiter outputs two purported banknotes, measure their
registers in the computational basis, without first verifying them,
and add the outcomes. When it outputs a purported banknote and a
certificate, measure the quantum register and add the certificate instead.
Extraction succeeds if the resulting vector lies in $S\setminus W$.
Malformed outputs count as extraction failures.

Let $e_1$ be the extraction success probability when this procedure is
applied to the counterfeiter's outputs in the experiment defining $p_1$.
In this experiment, the public circuits use the true strings
$\boldsymbol y_0,\boldsymbol y_1$.
We claim that
\[
 e_1\ge\frac{p_1}{2}-2^{r-\lambda}.
\]

For the two-register case, fix the classical data and let
$\ket\psi=\ket{S_{\boldsymbol x,\boldsymbol z}}$ be the ideal banknote
state. Put $\ket\phi=\ket\psi\otimes\ket\psi$.
Let $E$ project onto computational-basis pairs
$(\boldsymbol u,\boldsymbol v)\in\mathbb F_2^d\times\mathbb F_2^d$
with $\boldsymbol u+\boldsymbol v\in S\setminus W$.
Set $q=|W|/|S|=2^{r-\lambda}$, the fraction of vectors in $S$ that
belong to $W$, and let $I$ denote the identity on the relevant registers.
Then
\[
 \|(I-E)\ket\phi\|^2=q.
\]
For every vector $\ket\xi$ on the two output registers, Cauchy--Schwarz gives
\[
 |\langle\phi|\xi\rangle|^2
 \le 2\|E\ket\xi\|^2+2q\|\ket\xi\|^2.
\]
Hence $\ket\phi\bra\phi\le2E+2qI$.
Taking the trace against the counterfeiter's output state and averaging
over the classical data gives $p_1\le2e_1+2q$.

For the note-and-certificate experiment, fix a valid certificate
$\boldsymbol c\in S+\boldsymbol x$.
Let $E_{\boldsymbol c}$ project onto computational-basis outcomes
$\boldsymbol u\in\mathbb F_2^d$ with
$\boldsymbol u+\boldsymbol c\in S\setminus W$.
The same argument gives
\[
 \|(I-E_{\boldsymbol c})\ket\psi\|^2=q,
 \qquad
 \ket\psi\bra\psi\le2E_{\boldsymbol c}+2qI.
\]
Apply the second inequality to the output state conditional on each
valid certificate and average over certificates and the bank's data.
Invalid certificates contribute zero to $p_1$ and a nonnegative amount
to $e_1$. The total probability of valid certificates is at most one.
Thus $p_1\le2e_1+2q$ also holds in this experiment, proving the claimed
bound on $e_1$ in both cases.

To use this extraction procedure in the reduction to blindness, we must
generate the public circuits without knowing the true strings
$\boldsymbol y_0,\boldsymbol y_1$.
Modify the experiment by sampling independent uniform guesses
$\widetilde{\boldsymbol y}_0,\widetilde{\boldsymbol y}_1\in\bits^r$
and using them in the public circuits instead of
$\boldsymbol y_0,\boldsymbol y_1$.
Let $e_2$ be the probability that the same extraction procedure returns
a vector in $S\setminus W$ in this experiment with guessed strings.

Couple the experiments up to the end of delegation and the choice of
$T_0,T_1$. For every such execution, the guesses equal the true strings
with probability $2^{-2r}$. On that event the remaining experiments
coincide. On other events the extraction success is nonnegative.
Therefore
\[
 e_2\ge 2^{-2r}e_1
 \ge 2^{-2r}\left(\frac{p_0-\mu(\lambda)}2-2^{r-\lambda}\right).
\]

\paragraph{Replacing the delegated input.}
We now replace the bank's input by a fixed dummy input and show that
finding a vector in $S\setminus W$ becomes unlikely.
The joint distribution of $(S,T_0,T_1)$ can equivalently be sampled
by first choosing uniform $T_0$ of dimension $d-r$, then uniform
$W\subseteq T_0$ of dimension $r$, setting $T_1=W^\perp$, and finally
choosing uniform $S$ of dimension $\lambda$ subject to
$W\subseteq S\subseteq T_0$.
The equality of distributions follows because every admissible triple
has the same probability under either sampling procedure: the numbers
of subspaces and superspaces of the specified dimensions are constant.
Since the counterfeiter sees neither enlargement before the public
circuits are sent, this change in sampling order does not change the
experiment.

Let $M_S\in\mathbb F_2^{\lambda\times d}$ be the matrix whose rows
form the basis of $S$ used in delegation. Fix a full-rank matrix $M_*$
of the same dimensions, independently of all sampled spaces.
Replace the bank's delegated input $M_S$ by $M_*$, keeping the guessed
public circuits and the extraction procedure unchanged.
Let $e_3$ be the probability that extraction returns a vector in the
original set $S\setminus W$ in this dummy-input experiment.

To apply blindness, the reduction samples $(T_0,W,S)$ in the order
described above and submits $M_S$ and $M_*$ as the two candidate inputs
to the challenger. The challenger uses one of these inputs, without
revealing which one. The reduction relays the classical messages
between the challenger and the counterfeiter, and keeps $S$ for its
final membership test.

After delegation, it samples the guessed strings
$\widetilde{\boldsymbol y}_0,\widetilde{\boldsymbol y}_1$ exactly as
in the experiment defining $e_2$. It computes $B_0$ from $T_0^\perp$
and $B_1$ from $W$, and uses the guessed strings as the right-hand
sides of the public membership tests. It can therefore generate the
two public obfuscations without knowing the private strings
$\boldsymbol x,\boldsymbol z$.
It outputs one if the extracted vector belongs to $S\setminus W$,
and zero otherwise. Its probabilities of outputting one in the two
challenger experiments are exactly $e_2$ and $e_3$.
Lemma~\ref{lem:public-blind} therefore gives
\[
 |e_3-e_2|\le\nu.
\]

In the dummy-input experiment, conditional on $(T_0,W)$, everything
seen by the counterfeiter and hence its extracted vector is independent
of the uniform intermediate subspace $S$.
For a fixed vector in $T_0\setminus W$, the probability that it belongs
to $S\setminus W$ is
\[
 \frac{2^\lambda-2^r}{2^{d-r}-2^r}
 \le 2^{-\lambda+r+1}.
\]
An extracted vector outside $T_0\setminus W$ cannot belong to
$S\setminus W$. Consequently $e_3\le2^{-\lambda+r+1}$.
Combining the inequalities yields
\[
 p_0\le\mu(\lambda)+2^{r-\lambda+1}
       +2^{2r+1}\bigl(2^{-\lambda+r+1}+2^{-\lambda^b}\bigr).
\]
Every term is negligible, since $r=O(\lambda^\gamma)$ and
$\gamma<b<a<1$. This proves both claims, including for mixed states
and arbitrary entanglement with the counterfeiter's workspace.
\end{proof}
\subsection{Multiple issuances}

We use the standard signature-based conversion from a money
mini-scheme to a full scheme, as in~\cite{RS,Shmueli}.
Let $(\mathsf{SGen},\mathsf{Sign},\mathsf{SVer})$ be a classical
signature scheme secure against quantum adversaries with classical
signing queries. Such signatures can be obtained from \textsf{OWP}s; no additional assumption is needed here.

The bank generates $(\textsf{sk}_{\rm sig},\textsf{pk}_{\rm sig})$
and keeps a counter $j$. It increments $j$ at the start of each minting
session. On completing Construction~\ref{con:publicmoney}, it signs
the unambiguous encoding
$h=(j,O_0,O_1)$ and sends this header and its signature.
A note consists of these classical strings and the holder's quantum
register. Public verification first checks the signature under
$\textsf{pk}_{\rm sig}$, then uses the two membership circuits.
The serial counter prevents two issuances from having the same header.
After issuance, the bank may discard $S,\boldsymbol x,\boldsymbol z$
and all delegation data.

For classical redemption, the bank verifies the signature and the
certificate predicate, and accepts only if the serial is not already
spent. It then marks the serial as spent. This ledger is needed for
redemption; local public quantum verification needs no access to it.
The construction is therefore not claimed to be memoryless in the
sense of Definition~\ref{def:money}.

However, we believe our publicly verifiable scheme can also be made memoryless. The issuance counter can be replaced by sufficiently long random serial numbers, with negligible collision probability. The main difficulty is classical redemption: the current destruction certificate can be copied and replayed. A possible approach is to replace this certificate with an interactive redemption protocol using fresh random challenges. Any secret verification data could be stored in an authenticated encryption within the note's header, as in our private scheme. The bank would then retain only fixed keys. We leave this extension and its security analysis to future work.

We use the counterfeiting experiment of Definition~\ref{def:publicmoney}.

\begin{theorem}[Public semi-quantum money]\label{thm:publicmoney}
\textsf{iO} and subexponential \textsf{TDOWP}s
imply publicly verifiable semi-quantum money with polynomial-round
classical minting and classical certificates of destruction.
\end{theorem}
\begin{proof}
Correctness and preservation under successful public verification
follow from Lemma~\ref{lem:public-projector} and honest correctness
of delegation and signatures. Honest computational-basis measurement
gives a valid destruction certificate.

By signature unforgeability, except with negligible probability every
accepting output header is one that the bank signed. This reduction
generates the delegation and obfuscation data itself and uses its
classical signing oracle once per completed issuance.
Conditioned on there being no new signed header, if $w>q$, some
issued header has at least two counted outputs. As only one
certificate is counted per serial, those outputs are either two
quantum notes or a quantum note and a certificate.

We turn this counting argument into a one-issuance attack as follows.
Let $M$ bound the number of minting sessions. Guess a session index
$J\in[M]$, counting aborted sessions. Generate a signature key locally,
relay session $J$ to the one-issuance challenger, and simulate all other
sessions honestly. Sign the challenge session's returned verification
key exactly as in the full scheme. {Simulate classical redemption using the public checks and a local spent-serial list, and record every accepted certificate.}

At the end, run the public verification tests on all output registers
and check the classical certificates, including recorded redemptions.
If $w>q$ and there is no new signed header, select the first issued
header with at least two counted outputs, in a fixed ordering.
If this is the challenge header, return two accepted quantum registers,
or one accepted register and a valid certificate, as appropriate.
By Lemma~\ref{lem:public-projector}, the accepted registers pass the
challenger's verification again with probability one. This also holds
for initially entangled outputs.

For every $J$, the simulated interaction has exactly the real distribution.
The hidden guess is therefore independent of that interaction and of
which duplicate header is selected. A successful full attack yields
success in one of the two one-issuance experiments with loss at most
$2M$, including the choice between the two experiment types.

This contradicts Theorem~\ref{thm:public-one}.
\end{proof}

\end{document}